# Beyond Shared Context: Infrastructuring Human–Agent Work

Siân Lindley[1], Lev Tankelevitch[1], Advait Sarkar[1], Jack Williams[2], Richard Banks[1], Christian Poelitz[1], Britta Burlin[1], Yoonseo Choi[3], and Taketomo Isazawa[1]

*[1]Microsoft Research, UK, [2]Microsoft, Norway, [3]School of Computing, KAIST, Republic of Korea*

## Abstract

Generative AI makes it possible for people and agents to work through shared, human-centred abstractions such as goals and specifications (specs). The same content can be rendered in different ways, and teams can build their own tools around it, rather than being confined to conventional applications. We examine how such an arrangement was sustained in a collaborative context over nine months, through a reflexive case study of *the Assembly*, an experimental repository-based human–agent environment built in 2026. Drawing on repository records, working artefacts, discussions and project member reflections, we analyse processes of *infrastructuring*: negotiating shared conventions, reusing and adapting presentation and writing workflows, connecting goals to tools, and maintaining dependencies that shared files did not fully capture. Files that were human- and machine-readable supported appropriation and the development of personal and shared tools, but did not ensure shared meaning. Sustaining this relied on expertise, discussion and judgement. We distinguish operational, interpretive and social relationships between representations, and highlight the work of *relationship curation*: the situated judgement of which relationships to preserve, renegotiate or allow to diverge. We argue that collaborative AI systems should support the inspection and purposeful reconfiguration of relationships, rather than assume universal synchronisation or autonomous maintenance.

## Introduction

Much knowledge work is still organised around artefacts and the applications that produce them, such as documents, spreadsheets and slide decks. People’s goals, plans and ongoing activities have to be fitted into the structure these provide. Generative AI opens up a different possibility. Language models can consume and interpret heterogeneous context, generate code, and produce interfaces on demand. This points to a way of working in which information sits in a substrate of meetings, emails, conversations and data. Human-centred abstractions such as goals, plans, activities and the relationships between them guide interaction. The same content can be rendered in different ways to suit a person, their context and purpose. Rather than adopting tools built for generic needs, teams can build their own, shaped around how they work. Recent products point beyond the application as the unit of work, with AI-generated documents, spreadsheets and interfaces that are assembled around a task (e.g., Quick Docs, Amazon Web Services, 2026; Claude artifacts, Anthropic, 2026). In this paper we ask how people and agents working together can be supported in working through such abstractions, representations and tools, over extended periods of time.

We explored this question through the Assembly, an experimental environment built from January 2026 and used by a multidisciplinary research team from February to September 2026. The Assembly was designed so that abstractions such as goals, plans, activities and their relationships could be read and edited by both people and agents. We aimed for these representations to have particular qualities: to support collaboration and act as boundary objects (Star and Griesemer, 1989) between people and systems; to be situated, treating goals and plans as resources for action (Suchman, 2007); and to be tailorable to individuals, devices and contexts. We were also interested in the practices this might enable. For example, a representation might be reified (Beaudouin-Lafon and Mackay, 2000) as a standalone object and reused across different people, data or models.

The Assembly was not a finished system built to test these ideas, and what came out of the project is not as tidy as the vision described above. Its components and the practices around them took shape through the team’s own work. Goals, specs, agent instructions, interfaces and generated outputs were connected, adapted and repurposed as work progressed, and keeping those connections useful took continuing effort that resonates with CSCW accounts of infrastructure as a relational accomplishment. Seen this way, the questions raised by human–agent work extend beyond the quality of generated representations. They concern how relationships between abstractions, representations, tools and practices are established, adapted and sustained, and by whom.

The paper presents a reflexive longitudinal case study, drawing on repository records, working artefacts, discussions and project member reflections. Researcher involvement in developing and using the Assembly provides access to the situated work through which its components and practices evolved, while requiring attention to the distinction between design intentions, saved artefacts, reported experiences and our interpretations. The analysis is organised around four themes: building shared ways of working; reconfiguring human–agent workflows for presentation and writing tasks; connecting intentions, tools and work through representations of goals; and making shared content visible and actionable through bespoke tools. Together, these accounts illuminate how relationships between materials became useful, changed over time and required continuing attention.

We ask two research questions:

1. How were shared human–agent working arrangements configured, appropriated and maintained in the Assembly?

2. How did the roles of goals, specs, shared materials, agent instructions and generated artifacts change as knowledge work evolved, and what work kept their relationships useful?

We make three contributions. First, we provide a longitudinal, case-grounded account of infrastructuring in a collaborative human–agent environment, showing how relationships between heterogeneous materials were established, adapted and maintained. Second, we develop an understanding of these relationships as a site of design, distinguishing their operational, interpretive and social dimensions and examining how agent-supported work creates opportunities to adapt existing configurations and establish new connections. Third, we highlight relationship curation as the situated judgement of which relationships to preserve, renegotiate or allow to diverge. From this analysis, we derive implications for making relevant relationships and the current role of context visible, while preserving opportunities for human judgement and negotiation.

# Related Work

We position the Assembly at the intersection of three bodies of work. First, infrastructure and CSCW research positions collaborative technologies as ongoing sociotechnical accomplishments rather than finished systems. Second, research on shared representations, common information spaces, and provenance shows that making information persistent or mutually accessible does not by itself make it meaningful or current. Third, emerging workplace-AI research demonstrates that generative AI changes production, oversight, coordination, and expertise, while leaving comparatively less visible the work required to sustain shared agent-mediated arrangements over time. We finish by considering methodological precedents for learning from sustained use of systems built by their researchers.

## Infrastructure as an ongoing accomplishment

CSCW research has long understood collaborative infrastructure as an evolving sociotechnical accomplishment rather than a finished technical system. Star and Ruhleder (1996) conceptualise infrastructure as relational: it becomes embedded in practices, depends on conventions and standards, and is learned through participation, often becoming visible only when existing arrangements break down. Pipek and Wulf (2009) extend this perspective through the concept of *infrastructuring*, which challenges a separation between design and use by foregrounding continuing appropriation, adaptation and end-user development. Ribes and Finholt (2009) further emphasise the temporal tensions of infrastructure development, in which immediate needs must be reconciled with longer-term aspirations and sustainability.

This research aligns with accounts of the reciprocal relationship between technologies and organisational practices. Orlikowski (2000) examines how technological structures are enacted through recurrent use, while Leonardi (2011) describes how human routines and material arrangements become entangled over time. Dourish (2003) treats appropriation as the situated reinterpretation and repurposing of technology, rather than simply its use as designed. Jackson (2014) complements these insights by foregrounding repair, showing how breakdown and maintenance reveal otherwise obscured dependencies and labour.

CSCW research has also established the importance of relationships among the artefacts through which cooperative work is organised. Schmidt and Simone (1996) conceptualise coordination mechanisms as arrangements that support the management of interdependent activities, including through malleable and interconnected coordinative artefacts. Schmidt and Wagner (2004) show how ordering systems emerge from configurations of representations, tools and practices, while Bødker and Klokmose (2012) describe artefact ecologies in which the introduction or modification of one artefact can reorganise the uses of others. Together, these accounts establish that collaborative arrangements are sustained through evolving relationships among heterogeneous resources, not merely through the capabilities of individual technologies.

## Shared representations, common information spaces and situated meaning

A related body of CSCW scholarship examines how representations become meaningful across collaborative activities. Bannon and Bødker (1997) argue that common information spaces are actively constructed: shared access to information does not guarantee common interpretation. Star and Griesemer (1989) introduce boundary objects to explain how representations can retain a recognisable identity while accommodating different local perspectives. Lee (2007) extends this tradition through boundary negotiating artefacts, emphasising how representations participate in the negotiation of emerging collaborative relationships and divisions of labour.

These accounts challenge the assumption that consistency or uniformity is always necessary for cooperation. Representations may serve different purposes for different project members, and their significance can change as work develops. Ackerman and Halverson (2004) similarly conceptualise organisational memory through objects, processes and trajectories rather than static information storage. Understanding a representation therefore involves more than retrieving its contents: its history, relationships and circumstances of use can be consequential to its interpretation.

Taken together, these perspectives distinguish the persistence of information from its continuing relevance and meaning. Shared representations can support coordination without eliminating differences in interpretation, while their relationships, histories and status remain matters of situated collaborative work.

## Agent-readable context, memory and reconfigurable workflows

Recent AI research has developed mechanisms through which agents can preserve, retrieve and reorganise information beyond an individual interaction. Park et al. (2023) investigate generative agents that use memory, reflection and planning to support behaviour over time, while Packer et al. (2023) introduce MemGPT, which manages information through a hierarchical memory architecture.

Other approaches explicitly structure relationships among retained information. Edge et al. (2024) introduce GraphRAG, which organises information through graph-based representations to support corpus-level synthesis. Xu et al. (2025) propose A-MEM, in which memories can be dynamically organised and linked, while Jiang et al. (2026) develop MAGMA, representing semantic, temporal, causal and entity relationships through multiple graphs. Liu et al. (2026) likewise investigate evolving agent-memory processes. Complementary evaluation research, including Maharana et al. (2024) on long-term conversational memory and Wang et al. (2026) on fine-grained relational memory discrimination, examines the challenges of retaining and correctly distinguishing information over extended interactions.

Research on agent architectures also demonstrates how persistent resources can support reusable activity. Wang et al. (2024) introduce Voyager, which accumulates executable skills for subsequent reuse. Wu et al. (2024) develop AutoGen to support configurable interactions among agents, while Hong et al. (2024) investigate structured multi-agent workflows through MetaGPT. These systems demonstrate technical approaches to retaining experience, distributing responsibilities and reusing procedures across tasks.

Practitioner accounts from software engineering go further, proposing that the repository, rather than the document, is becoming the primary medium of interaction between people and agents. Drawing on their experience of building a software project with agents, de Halleux, Syme and Zorn (2026) argue that agents need what documents lack and repositories provide: stable references, change tracking and decomposability. In their approach, humans declare intent, agents elaborate it into artefacts, and documents become renderings of a repository that serves as the source of truth. They suggest that this pattern may generalise beyond software to other knowledge work; a question that our own work sheds some light upon.

However, technical persistence and relational representation should not be conflated with shared social understanding. A system may retrieve relevant information, establish links or execute a reusable workflow without determining whether its instructions remain appropriate, or whether different collaborators agree about its significance (Lindley et al., 2026). Software-engineering research has begun to examine these maintenance problems empirically. Chatlatanagulchai et al. (2026) analyse agent README and context files, showing that persistent repository instructions are evolving artefacts rather than static documentation. Khelifi et al. (2026) investigate GitHub agentic workflows, in which natural-language instructions and execution configurations require continuing maintenance. Shanto et al. (2026) examine the adoption and consistency of multiple agent-instruction formats, identifying potential divergence between coexisting guidance. The benefits of additional context are also conditional. Gloaguen et al. (2026) found that repository-level context files did not generally improve coding-agent task success in their evaluations, while increasing inference costs by more than 20%. Their findings concern particular coding-agent settings, but nevertheless challenge the assumption that more comprehensive instructions necessarily improve performance.

Together, these studies establish technical possibilities for persistent memory, structured relationships and reusable workflows, alongside emerging evidence that agent-readable resources require maintenance and evaluation.

## Human–agent collaboration, evolving representations and situated oversight

HCI research increasingly examines how people and agents jointly construct and reorganise representations of work. Chen et al. (2026) introduce the *Malleable Workspace* model, examining how humans and agents develop work representations and act through them within wider environments. Their analysis highlights the changing organisation and roles of representations. Zhou et al. (2026), through CoNode, explore how collaborative design knowledge can be captured, visualised, reused and recombined through workflows. Guan and Rieh (2026) further develop a conceptual account of sensemaking involving multiple humans and agents, foregrounding the coordination of interpretations across participants. Lindley et al. (2026) frame shared understanding in human–AI teams as dependent on durable representations of collaborative work coupled with coordination properties that support their interpretation in the moment, and interaction mechanisms through which their status can be understood and altered.

Questions of agency and authority are equally important. Sun et al. (2025) examine how agency is negotiated in human–generative AI creative work, while Zhang et al. (2025) review configurations of agency and control in human–AI co-creation. These perspectives treat control as something shaped through interaction and the organisation of activity, rather than simply allocated once between a human and a system.

Workplace studies place these interactions within broader organisational contexts. Dillon et al. (2025), in a randomised field experiment involving 7,137 workers across 66 firms, found reductions in email time without evidence of widespread changes in task composition. Yu et al. (2026), analysing workplace activity following AI adoption, report increases in both productivity-oriented and communication actions, with a relative shift towards individual productivity activity among intensive users. These studies provide evidence about changing work patterns, although activity measures offer limited insight into the situated interpretation and maintenance of shared resources.

Other studies examine collaborative practice more directly. Dell’Acqua et al. (2026) investigate how generative AI affects teamwork and the integration of expertise in a field experiment, while Xiao et al. (2025), through longitudinal research in software development, document changes in collaborative culture alongside persistent coordination challenges. These findings caution against equating improvements in individual task execution with transformations in collective work.

Across these literatures, human–AI collaboration emerges as a continuing process of configuring activity, interpreting representations and exercising judgement. Technical systems can support the production and reorganisation of work, while empirical studies show that delegation, oversight and coordination remain dependent on situated expertise and organisational circumstances.

## Learning from systems built and used by researchers

Studying evolving technologies through sustained use has a longstanding methodological tradition in HCI and CSCW. Early media-space research, including Bly, Harrison and Irwin (1993) and Dourish et al. (1996), drew on ongoing use to understand how collaborative practices and conventions developed around communication technologies. Such approaches provide access to appropriation and longer-term change that may be difficult to observe through short-term evaluations.

Neustaedter and Sengers (2012) conceptualise *autobiographical design*, in which researchers develop and use systems to address genuine needs. This affords detailed experiential understanding while introducing challenges of researcher involvement, atypical use and selective interpretation. Zimmerman, Forlizzi and Evenson (2007) describe the complementary process of research through design; the production of knowledge through designing and making artefacts, while Gaver (2012) emphasises the provisional and generative character of design knowledge. Hayes (2011) further develops the relevance of action research to HCI, foregrounding participation, intervention and iterative reflection.

These approaches demonstrate how longitudinal, participatory and reflexive work can reveal the evolving relationships between technological arrangements and working practices. They also underscore the importance of distinguishing observed activities from researchers’ interpretations, and situated design knowledge from claims of general applicability.

## Summary

In summary, research has shown that collaborative arrangements are sustained through continuing work and evolving relationships among artefacts. Research on shared representations shows that making information persistent or accessible does not guarantee that it is meaningful or current. Work on agent memory, agentic workflows and human–agent collaboration establishes new technical possibilities, while leaving open how shared arrangements are maintained over time. The Assembly provides an opportunity to examine this question in practice. The remainder of the paper is organised as follows. We first describe the Assembly and the team that built and used it, including its infrastructure, the agents, workflows and tools it comprised, and how these changed over time. We then set out our analytic approach, before presenting four themes: building shared ways of working; reconfiguring human–agent workflows; connecting intentions, tools and work through goals; and making shared content visible and actionable through tools. In the Discussion, we draw on these themes to consider infrastructuring in human–agent collaboration, the development of intent, appropriation and the reconfiguration of relationships, and relationship curation. We close with limitations and a conclusion.

# The Assembly and Its Use Context

In this section, we describe the Assembly and the project team that developed and used it.

## Participants

This embedded research was undertaken by a project team investigating human–agent collaboration. Project members were simultaneously researchers, developers, and users of the system. Building started in January 2026, and the team started to use the Assembly as a primary site of work from February, wrapping up in September 2026 when the project concluded. The team comprised ten people over this period, from disciplines including HCI, machine learning, programming languages and design. One member was an intern and one joined the project team as their supervisor, between June and August. Two members left the project, one in April and one in August. The other six project members used the Assembly for the duration of the project. Members differed in their prior experience of working in repositories. Some, particularly those with ML and PL backgrounds, were used to version control and code review, while others had rarely used a repository as their main place of work and learned to do so as the Assembly was built.

### *Ethical considerations*

This study draws on two kinds of data. Most were generated in the course of the team’s own work (repository records, meeting transcripts, engineering report contributions and working artefacts), were analysed retrospectively, and were not considered human-subjects research. Additional specific workflow discussions were conducted prospectively for research purposes, and this collection was approved by the organisation’s institutional review board (IORG0008066, IRB00009672).

Before conducting the analyses reported here (including retrospective analyses), we sought informed consent from all ten project members for their data to be analysed and used in research publications. This allowed us to agree what analyses would be conducted and how. Consent distinguished between sources of evidence: members could exclude categories of material or decline the use of quotations or examples relating to them, and these choices were respected. Members could opt out of reflection, analysis and paper-writing without consequence, and reviewed data and quotes before publication. We treated consent as distinct from involvement in the project and from authorship.

Members are identified by pseudonymous labels (P1–P10). Because the team is small and roles are visible in the repository, we cannot rule out that colleagues could identify some contributors, so we removed or redacted identifying details in screenshots and project names. The authors’ overlapping roles as designers, users and analysts raise questions about voluntariness and power, particularly where members differed in seniority or continuity of involvement; we return to these in Positionality.

## The Assembly

The Assembly was a shared repository-based working environment comprising a range of materials, including documents, project goals, specs, software tools, and AI agents. Project members used the Assembly for a variety of research and design tasks, including writing, meeting and presentation preparation, literature review, goal review and planning. The Assembly was also a site for prototype development: agents and interfaces, including document editors and canvases, were developed by project members to fit workflows for themselves and for the wider team.

The team developed and adapted the components of the Assembly over time. It changed between January and September 2026 both in terms of contents and connections, as new artefacts and software were added and developed, and as links to external tools such as Figma and Microsoft Word were established. Work could therefore span agent conversations, bespoke interfaces and external tools. The ways in which this was accomplished developed throughout the project.

Below, we describe the Assembly’s infrastructure, ways of interacting with it, and how these changed over time, to contextualise the rest of the paper. We draw on an analysis of its Git history from January to September 2026, combining commit records with nine selected historical snapshots. The snapshots allowed us to examine the repository’s contents at different points, while commit histories showed how code, agent instructions, workflows, goal files and other artefacts were added, revised, moved or removed. For selected workflows and outputs, we traced related paths and versions, documenting grouping decisions rather than treating every file as a distinct tool or product. We also distinguished resources present at a particular snapshot from those preserved anywhere in the period.

The analysis was researcher-led, with a coding assistant supporting extraction, comparison and checking. Commit activity was organised using Git author timestamps converted to UTC; snapshot comparisons used fixed historical revisions, with their actual dates recorded because some preceded the end of the month. Three separate general-purpose AI-agent contexts wrote fresh computations for selected descriptive measures. Analysts A and B were configured with the model identifier gpt-6.1-sol, and Analyst C with claude-opus-5.6. All three recomputed monthly commit counts and tracked-file totals at the nine historical snapshots, reproducing the corresponding series reported below. These checks tested computational and documentary consistency. Git records what was saved and changed, but does not provide a complete account of interactions, local or unpushed work, or precisely when the underlying activity occurred.

### *Infrastructure*

The Assembly’s infrastructure combined a shared GitHub repository with services and software running on project members’ machines. Git retained saved versions and supported the sharing of changes. Python and Node services supported browser interfaces, agent sessions, document processing and other functionality (to be described in more detail below). Retrieval and memory components included GraphRAG, which supported indexing and querying of document collections and their relationships, and Memora, which supported storing and querying semantic memories. The repository provided a common place to store material, but did not make local interactions with AI models or changes to artefacts available to everyone. Edits needed to be saved, committed, and pushed to Git; the edits of others needed to be pulled; and interactions with AI models were not stored unless they were intentionally shared.

Figure 1 provides an overview of the repository’s size and recorded change activity during the project.

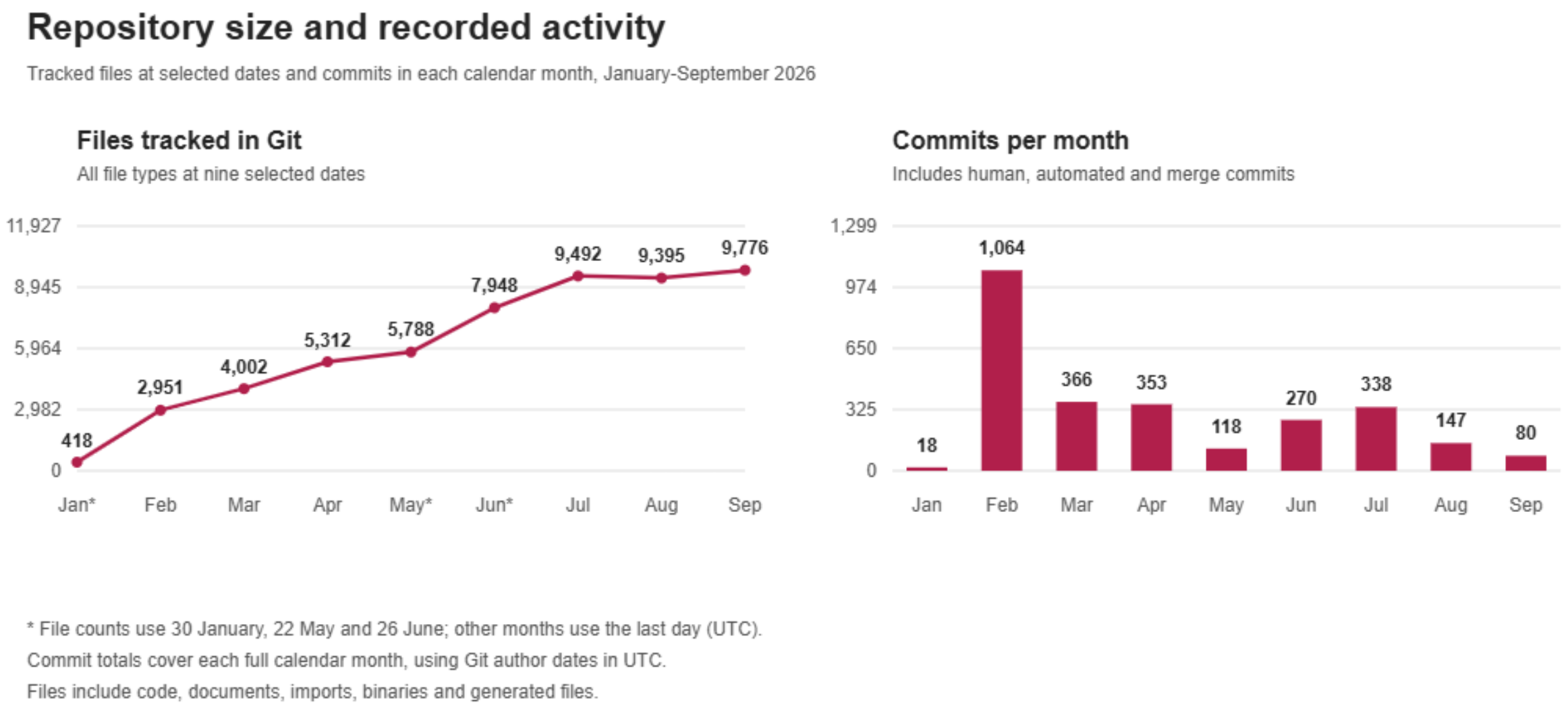

*Figure 1. Repository size and recorded activity, January–September 2026. Left: all files tracked in Git at nine selected dates, including code, documents, imports, binaries and generated files. Right: the number of commits in each full calendar month, including automated changes and merge commits. Commit months use Git author timestamps converted to UTC. The file snapshots use 30 January, 22 May and 26 June, and the final calendar day for the other months.*

The Assembly was designed to make its working material readable by both people and AI models. Its organization included:

- a goal architecture for recording intentions and linking them to specs and commits;
- a shared context, or “grounding”, of research materials, meeting records and other documents;
- agent files defining task-specific roles and instructions;
- automated workflows;
- skills describing reusable procedures;
- tools providing software operations that people or agents could use to do work.

These were deliberately stored as inspectable files rather than as hidden application state. Human-readable prose, primarily in Markdown, was combined where needed with structured metadata, identifiers and links that software and agents could process. A key goal for the Assembly was that people and agents could work from the same explicit representations, and that people could read and edit the goals, context and instructions shaping agent activity.

In the following, we outline the goal architecture, the agents that used this, and the context which grounded that use. We then describe how project members interacted with the Assembly, including the bespoke tools and interfaces that were developed.

### *Goals and Specifications*

Goals were a key part of the Assembly infrastructure, written in Markdown, assigned a Globally Unique Identifier (GUID), and stored in a dedicated “.goals” subfolder in GitHub. The collection included files for individual goals stored in personal folders, project-level goals in a team folder, and dedicated folders for various targeted efforts to prepare for events, meetings, or to generate specific outputs. Goals here are defined as explicit, editable statements of an intended outcome or direction of work, recorded so that people and agents can refer to them when planning, acting or reviewing progress. Goals supported a commit-to-goal mapper, which associated saved repository changes with goals, and visualisations built on top of this, including

Goal River, a timeline of commit activity in relation to goals (see Figure 2). The repository-wide Agent Awareness Protocol, introduced in April, instructed coding assistants working with the Assembly to read relevant goal files, explain how proposed actions related to those goals, and seek human direction when goal alignment was unclear. This was made explicit when interacting with coding assistants in Visual Studio Code (VS Code) or via Copilot CLI (Command Line Interface); messages would show that a goal or goals were being “advanced” by the work, signalling to the user the intent that was shaping the agent’s behaviour. When working with bespoke Assembly agents (to be described in more detail below), goal files formed part of the context that was specifically provided to them.

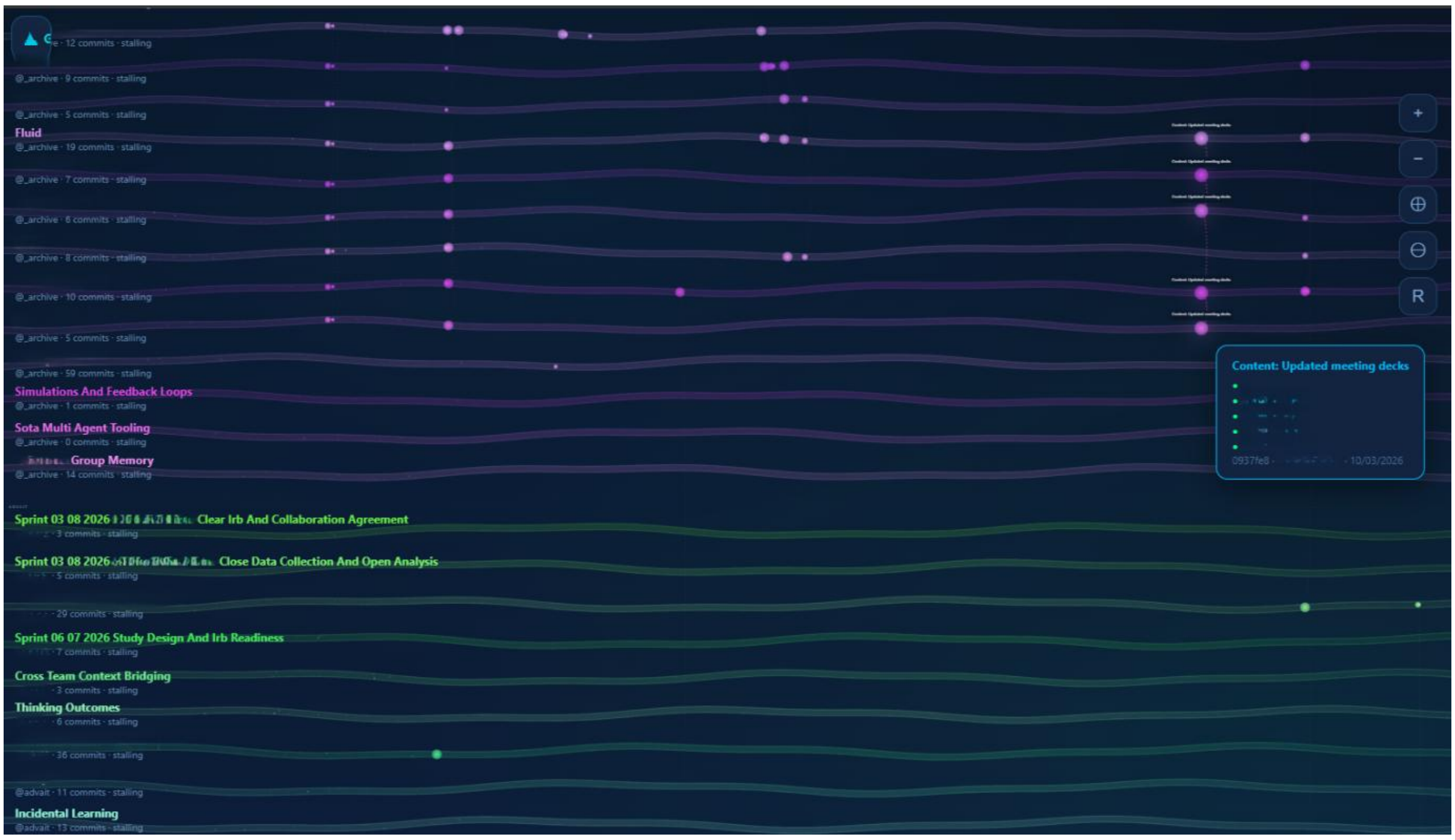

*Figure 2. Screengrab of a zoomed-out view of Goal River: a timeline linking repository commits to goals to show recorded activity alongside stated intentions. Project members’ names and other identifying details are redacted. Goals are listed on the left, and are colour coded by project member. (Many are redacted.) Dots show commits; a commit can be connected to multiple goals. One commit, “Content: Updated meeting decks” is selected, showing how it works across multiple goals. (Goals are listed as bullet points in the pop-out but are redacted here.) A redacted panel on the right lists project members, their goals, and number of commits.*

Thus, goals were part of the arrangement through which people and agents articulated and undertook their work. These were sometimes complemented by specs, which were also written in Markdown. Specs recorded requirements, constraints and intended outcomes of proposed tools, activities or artefacts, providing a shared reference for people and agents when creating, reviewing and revising the work. Like goal files, specs could be edited as understanding or requirements changed over time.

Figure 3 shows goals, specs and the mapping files that associated goals with work recorded in the Assembly. This shows that, across the nine months, the Assembly accumulated an expanding collection of goals, specs and mapping files, suggesting a continued development and retention of resources for organizing human–agent work.

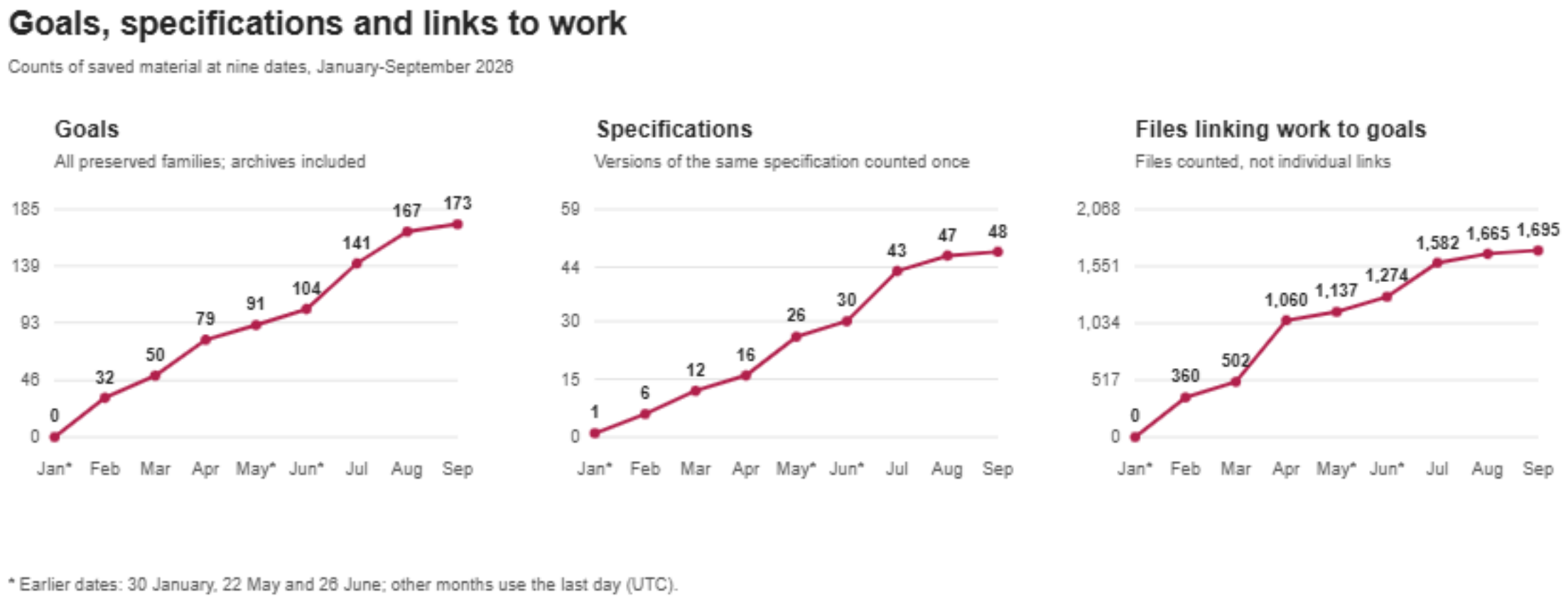

*Figure 3. Goals, specs and links between goals and work in the Assembly, January–September 2026. Left: the number of distinct goals, including goals retained in archive folders. Centre: the number of distinct specs. Versions of the same goal or spec are counted once; documents whose status as specs was uncertain are excluded. Right: the number of files recording links between work and goals. Each point shows what was present in the repository at one of nine selected dates, not the number added that month.*

### *Grounding*

The Assembly provided shared context to inform people’s and agents’ work; this was facilitated by the aspiration to make everything human- and machine-readable. In one sense, everything in the Assembly formed part of this grounding, including goals, workflows, skills, interfaces, and the agents themselves. However, some aspects of grounding were intended to provide context for *both people in the project and agents in the Assembly*. The team curated this context by (i) adding key background materials to guide content generation, and (ii) importing project meeting transcripts on an ongoing basis (meetings were already recorded to support the needs of a distributed team). Project members also inserted materials to support ongoing work as the project progressed (such as research papers); these were added to the background material. (iii) A third category of research outputs and deliverables, such as presentations, papers and analyses, were co-generated with agents in the Assembly. These were stored in the Assembly by default but, of course, also became part of its grounding. The Assembly was initially architected to separate imported materials from generated content, but this distinction was not maintained by the project team over time and attempts at re-architecture were made (more on this below).

Figure 4 shows how meeting records, context documents, and generated artefacts grew in number in the Assembly between January and September 2026, levelling off towards September. *Folders of meeting records* contain transcripts, summaries and related files. *Other context documents* are document-format files in the context collection, outside its meeting-record directories, including saved agent conversations, research background material and planning documents. This includes text, PDF, Office/CSV and HTML files, plus JSON files in the conversation collection. *Outputs linked to specs* are distinct work products developed by working in the Assembly. These are associated with a written spec or brief, with drafts, versions, adaptations and exported copies counted together as “families”. The outputs included in Figure 4 (right panel) contain 28 groupings, 26 of which relate to slideshows, and two of which relate to written work: one proposal family and one position-paper family. (One presentation family present earlier was deleted, as the meeting was cancelled, hence the total of 27 in September.)

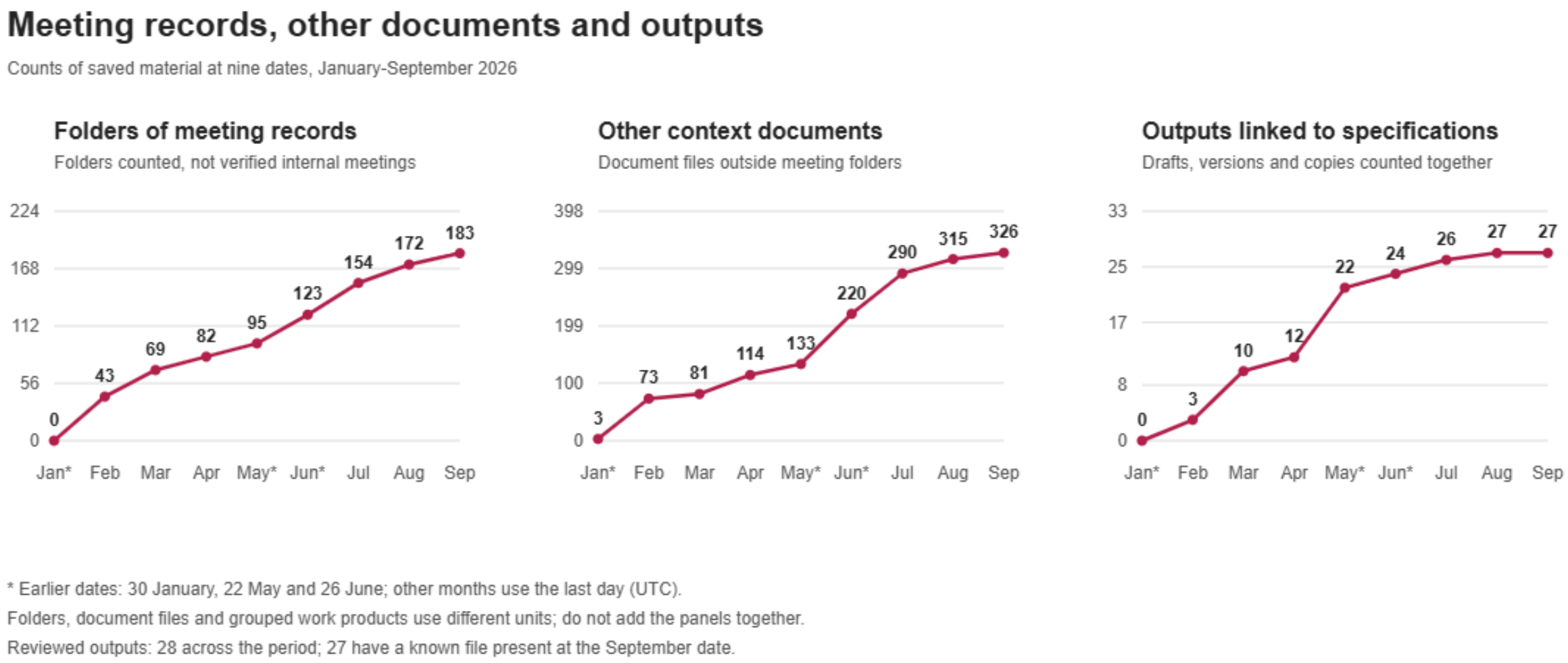

*Figure 4. Meeting records, other context documents and outputs, January–September 2026. Left: folders containing meeting records. Centre: document-format files outside the meeting-record collection; images and non-document formats are excluded. Right: distinct work products linked to specs, with drafts, versions, adaptations and copies counted together. Each point shows saved material at a selected date, not the number of items created that month.*

### *Agents, Workflows, Skills and Tools*

*Agents* in the Assembly were named, task-specific configurations of an AI assistant. Their definitions specified a role, relevant context and procedures, and, where needed, tools the assistant could use. These instructions were stored as Markdown files in the repository so that people could read and edit them. Agents were not separate applications or continuously running services: they provided task-specific support within a conversational session with a coding assistant in VS Code or Copilot CLI, allowing people to ask for help with a particular activity without restating the full procedure each time.

The full agent catalogue is in Appendix A (Table 3), grouped by type of work. Examples of the sorts of work agents were designed to do include goal management, research and content generation, analysis and critical thinking, literature and research curation, and intentional reflection on the experience of working with the Assembly. For example, the Goal Check-in agent supported goal review, while PDF Ingest converted academic PDFs into repository Markdown.

Figure 5 shows the number of agent definitions at each snapshot, rising sharply from one in January to 22 in May, and then increasing more steadily to 29 in the September snapshot. The historical catalogue contains 31 agent identities.

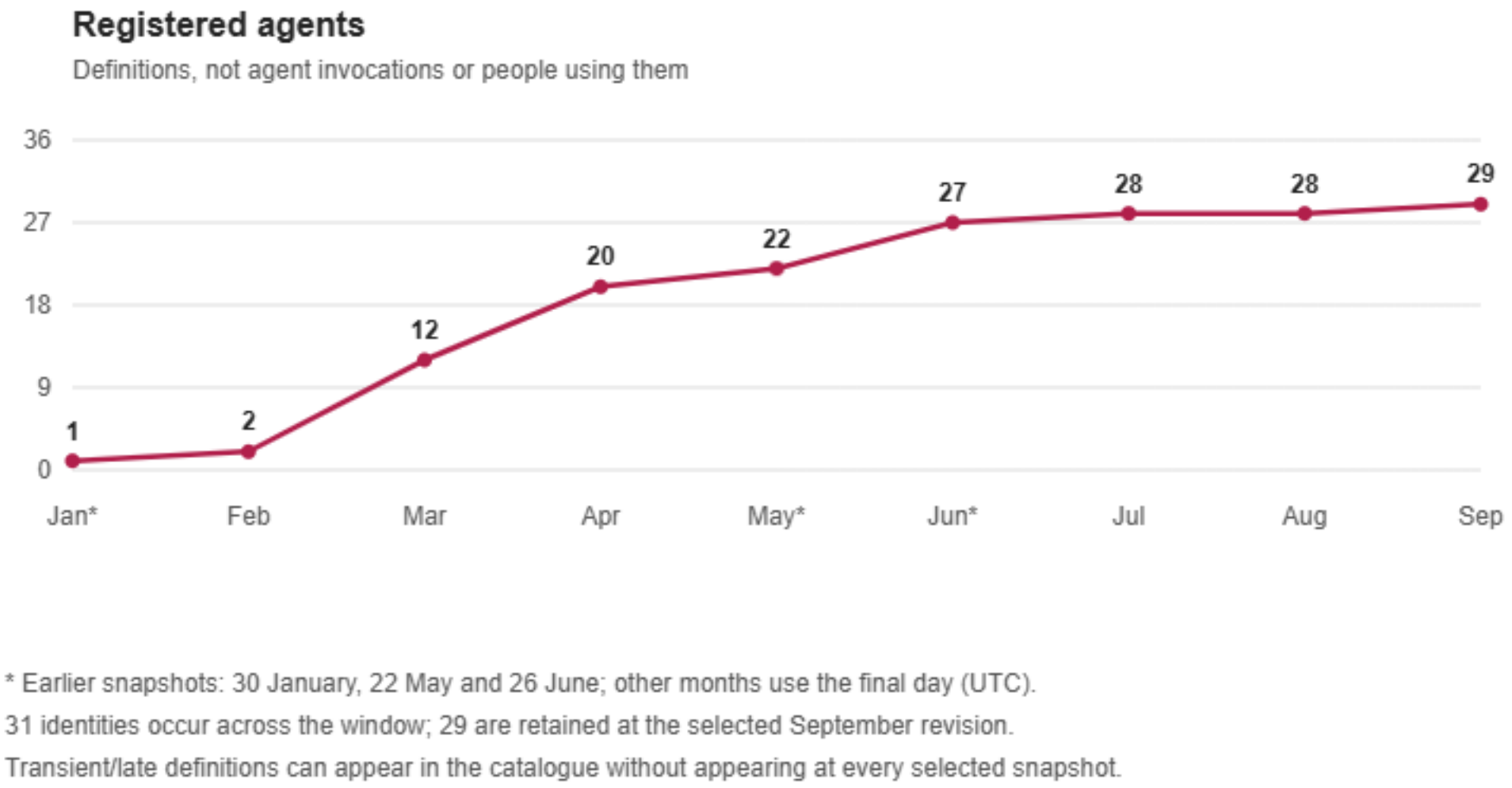

*Figure 5. Registered agents, January–September 2026. Counts of root registered agent-definition files at the selected snapshots.*

The Assembly agents described above were typically invoked by a user for a particular task. In contrast, *automated workflows* could call an AI assistant or run software directly, when triggered by a schedule or event. Automated workflows are configured processes in which software carries out a set of tasks, such as a new commit or an issue comment, without a person having to request each step. Figure 6 shows the number of automated GitHub workflow definitions stored at nine selected dates, rising quickly between January and April, more slowly to July, and then remaining level. These include both work-support automation and software checks or deployment.

Examples of automated workflows included:

- Weekly Engineering Report: create a GitHub issue summarizing the week’s engineering work.
- Update Report with Contributor Context: use project members’ comments on the Engineering Report to add context or corrections.
- Tag Commit Goals: match Git commits to project goals and propose updates to the ongoing goals pull request.
- Clean Transcripts: clean up newly saved meeting transcripts in VTT format. Summarize the discussion in relation to project goals.
- Check TipTap Bundle: check that the saved build of the rich-text editor is up to date with its source code.

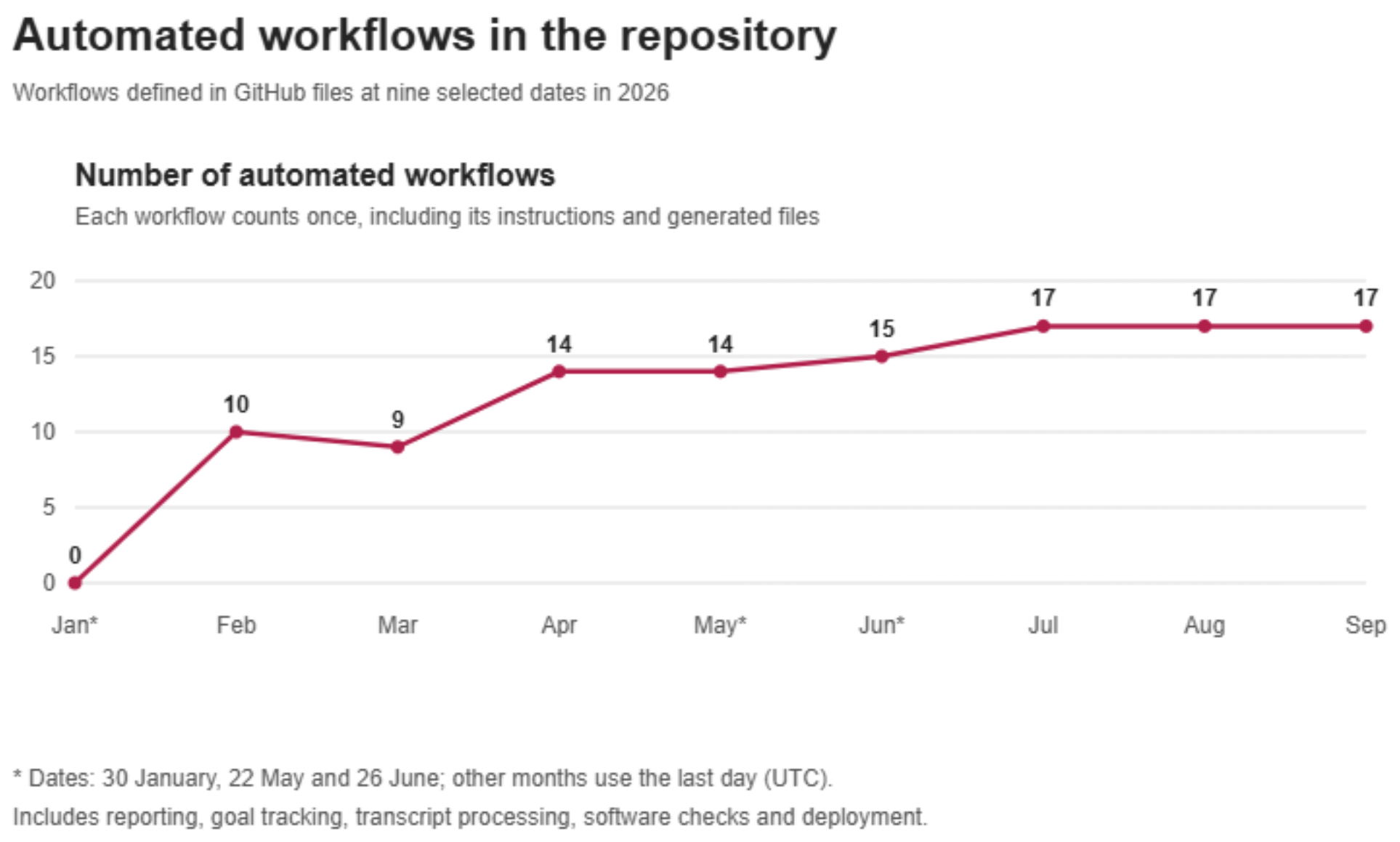

*Figure 6. Automated workflows, January–September 2026. Number of automated GitHub workflows defined in the repository at each selected date. The total includes reporting, goal tracking and transcript processing, as well as software checks and deployment.*

Agents and workflows could leverage skills and tools. *Skills* are reusable sets of instructions for carrying out a particular task. A skill could describe what material to read, which steps to follow, which tools to use and what the result should contain. Skills made such procedures available to a coding assistant without someone having to explain them again for each task. *Tools* provided software functionality for doing work, such as searching stored material, processing documents or editing presentation cards. They included applications that people could operate directly via interfaces, and background software used by other components. GraphRAG’s indexing and search functionality and Memora’s memory storage and retrieval are examples of background functionality.

Figure 7 shows how skills, tools, agents, workflows, and interfaces could work together in the Assembly.

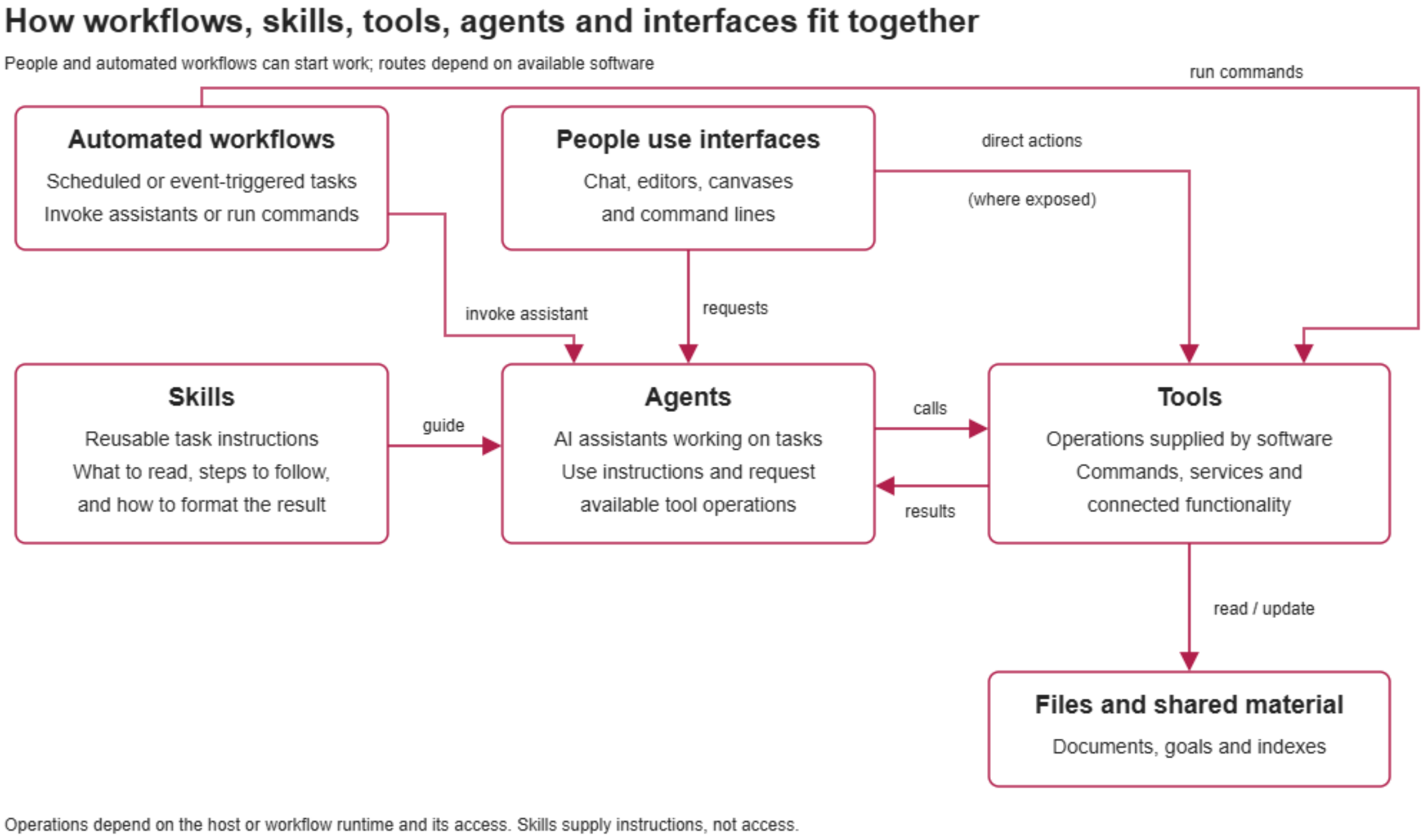

*Figure 7. How skills, tools, agents, workflows and interfaces fit together. Skills guide an agent’s work; tools provide operations that the agent can request. Automated workflows can invoke an AI assistant or run software directly on a schedule or in response to an event. User interfaces can pass requests to agents or call software operations directly. Tools can read or update shared material. Arrows represent possible routes.*

Figure 8 shows how the repository’s number of skill definitions and software-tool families changed across the nine timestamps. The tool inventory includes background processing as well as user-facing applications. Root skill definitions across .github/skills and .claude/skills rose from two in February to ten in June, reaching and remaining at eleven through September. Tools rose steadily over the nine months, peaking at 48. Skills installed outside the repository and operations supplied by external hosts are not counted.

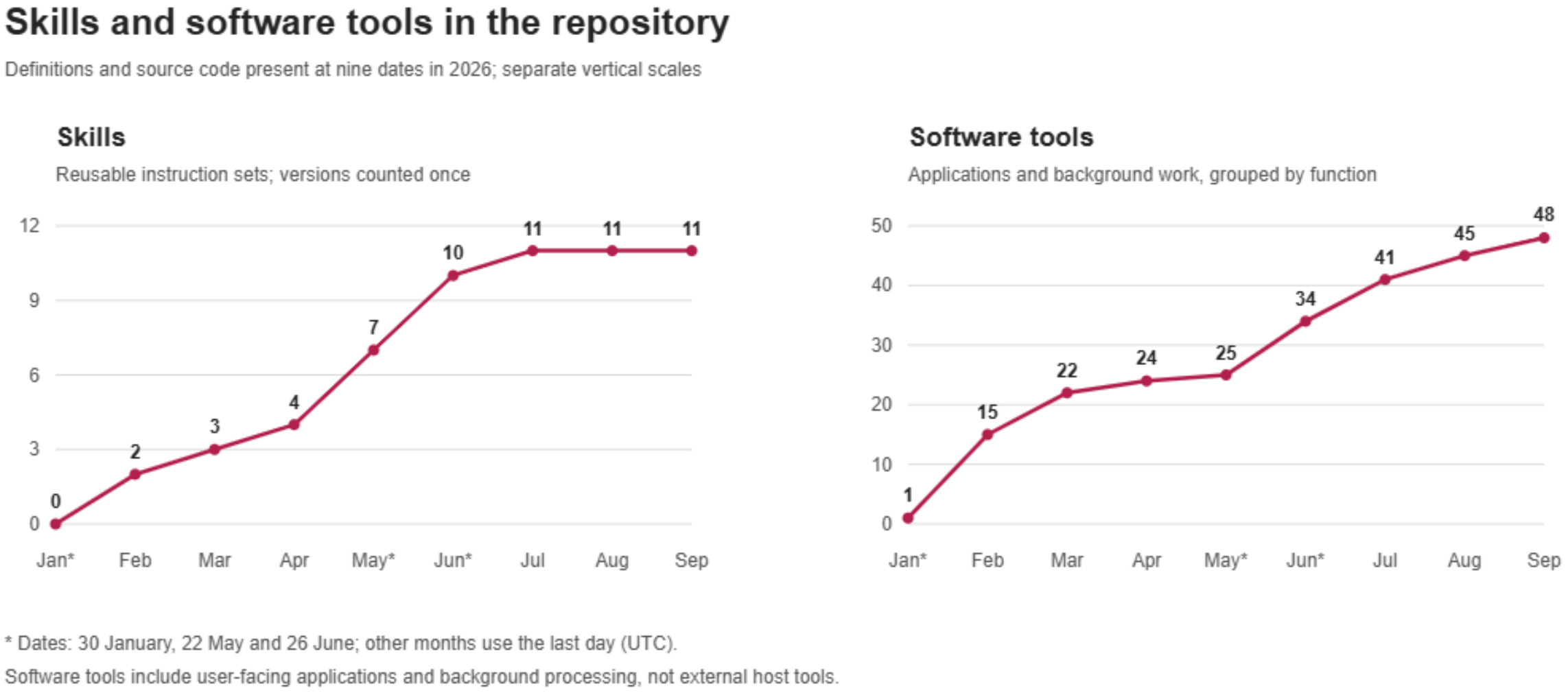

*Figure 7. Skills and software tools, January–September 2026. Left: skill definitions stored in the repository. Right: software-tool families, including applications and background processing.*

### *Interfaces*

Project members had various ways of interacting with the Assembly. One option was to work using VS Code, with a local copy of the repository open as a workspace. Project members could browse and edit documents and code, inspect changes through Git, and work with a coding assistant. Copilot CLI provided a conversational interface from a terminal, including a terminal within VS Code. This made it possible to move between asking for help, inspecting the files an agent produced, and editing those files directly. The repository also contained a VS Code extension for collaborative prompting and session-file interaction.

Other components provided graphical interfaces in a browser or an Electron desktop application. Browser interfaces were backed by locally running services, started through a project launcher. When triggered, the launcher started up a Copilot chat workspace (Figure 8), the Assembly Web landing page (Figure 9), two goal interfaces (Goal River, shown in Figure 2, and Goal Provocateur, not shown), and an application called Living Layer (Figure 10). Goal River linked repository commits to goals in a flowing timeline. Goal Provocateur used rules and AI suggestions to highlight possible tensions, overlaps and assumptions in goal records for people to review. Living Layer made the relationship between a document and its intended purpose something to review. It paired a Markdown document with a spec or goal, extracted goals, criteria and constraints into a structured model, and displayed that model alongside the document for people and agents to work with. The Assembly Web landing page provided links to collections of pages, including for navigation of and importing to the repository, meeting preparation and presentation delivery, goal-management and planning, and sharing of prototypes. Interfaces took various forms, including rich-text Markdown editors, card-based canvases, and visualisations. The available collection changed over time. Work could therefore involve editing repository material directly, asking a coding assistant or a named Assembly agent to work on it, or operating a purpose-built tool through the Assembly Web or another interface.

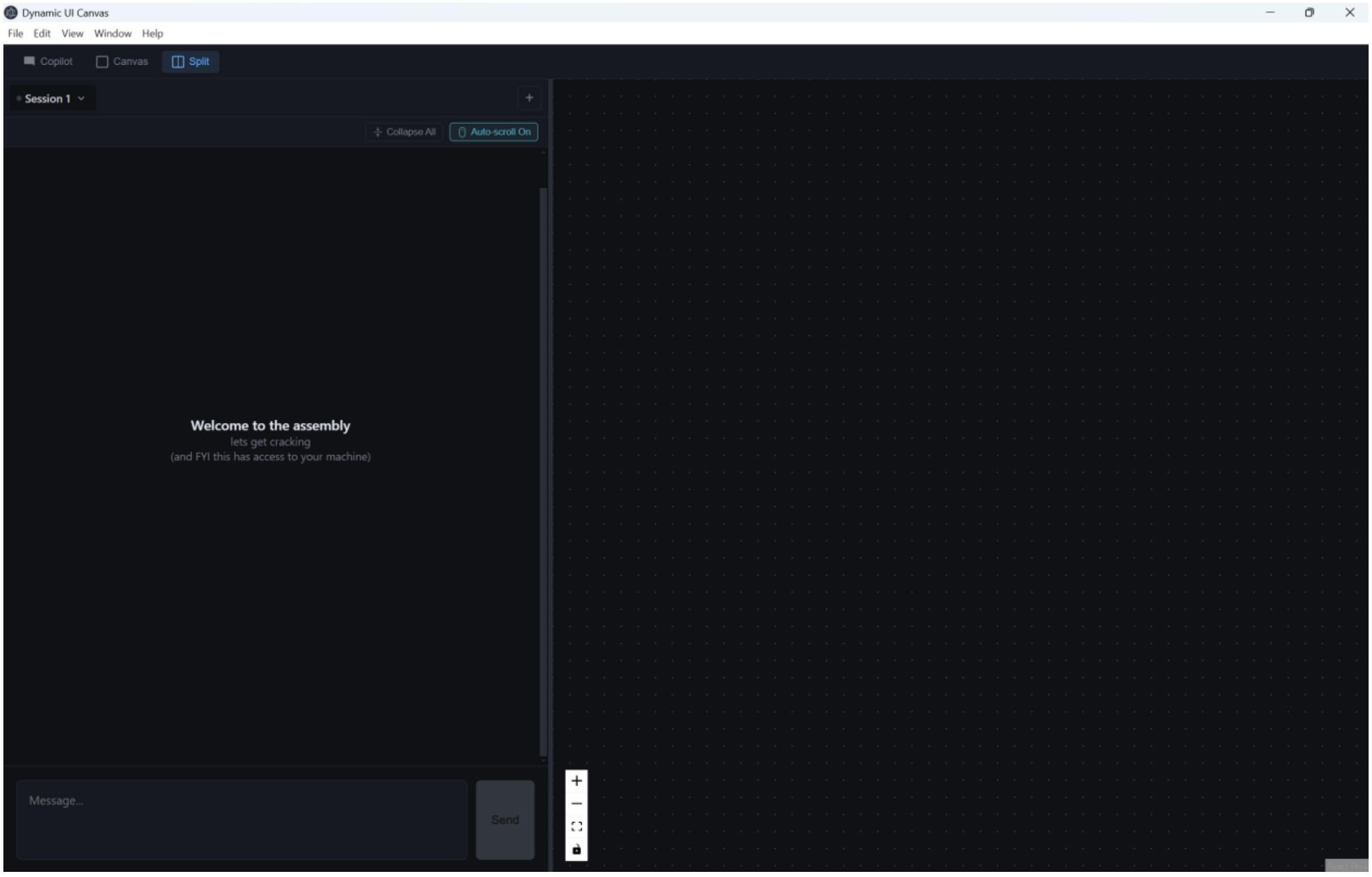

*Figure 8. Copilot chat interface for interacting with an agent in the context of the Assembly, with an (empty) shared canvas on the right.*

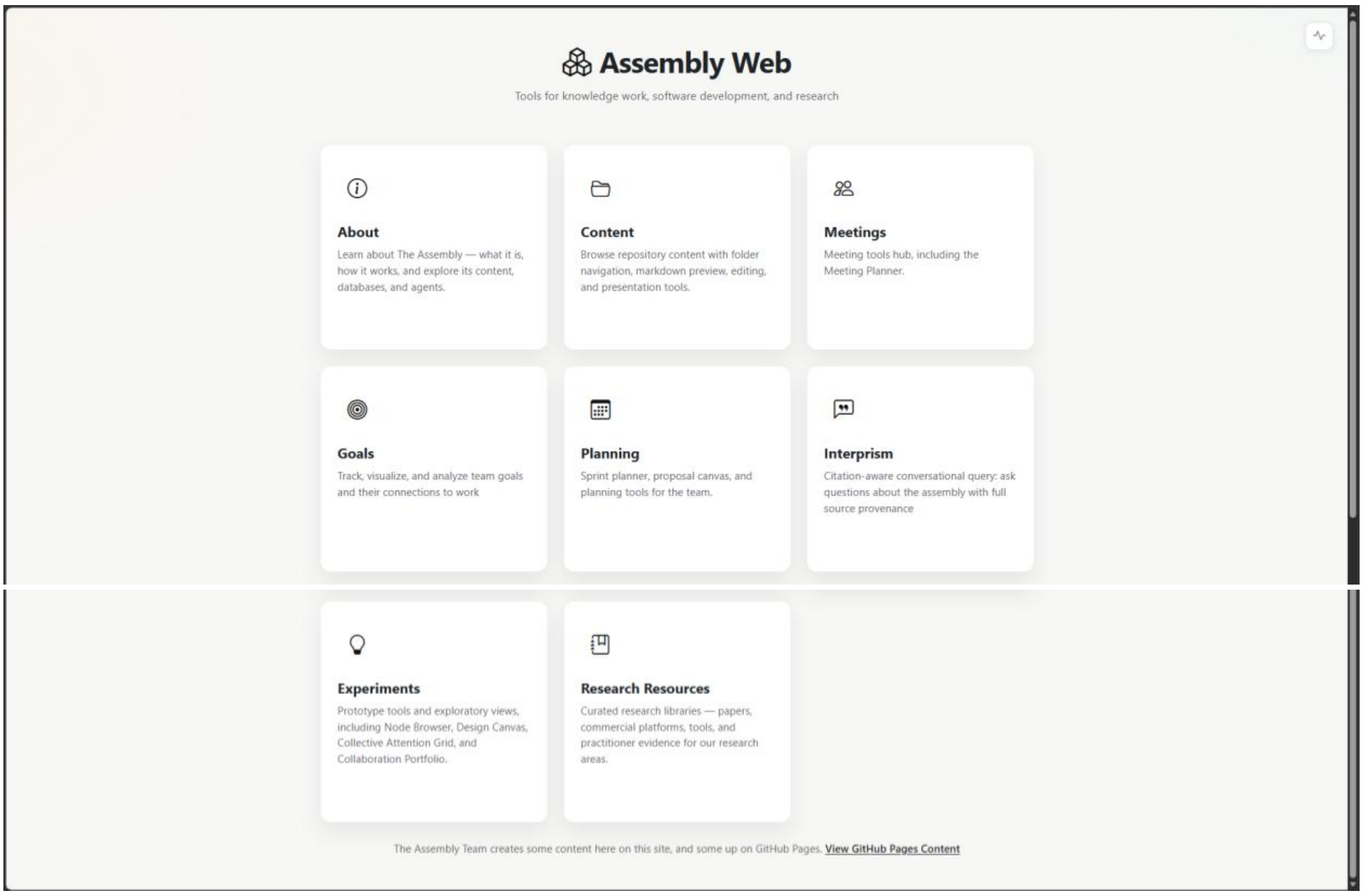

*Figure 9. The Assembly web landing page, as shown in September.*

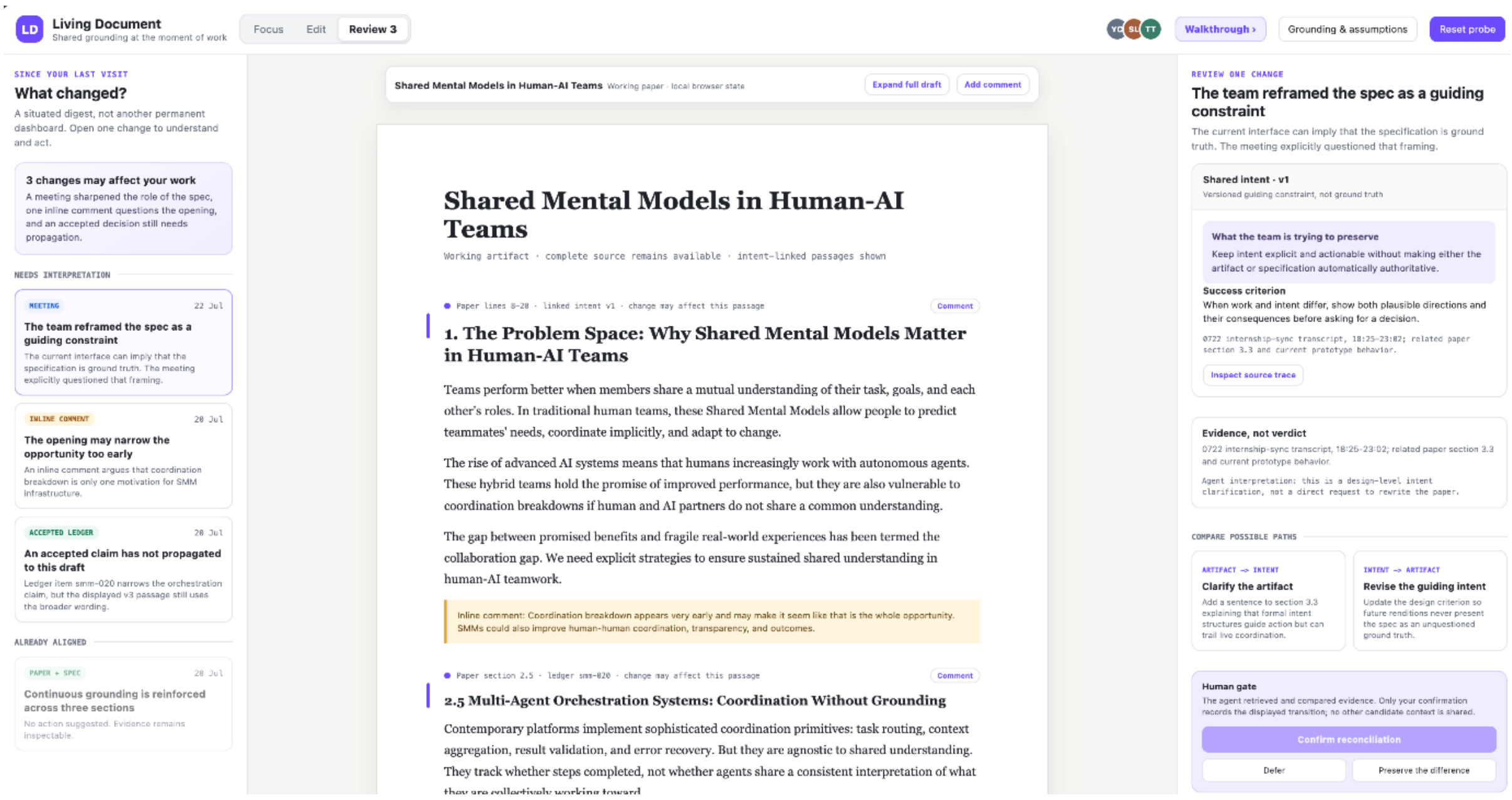

*Figure 10. The interface to Living Layer, a tool to connect specs to written documents so that this relationship can be reviewed over time.*

Additional interfaces to the Assembly were integrated into other applications. Word and PowerPoint add-ins were designed to extract document content into the repository, while Figma integration supported the movement of material between visual boards and repository documents. These connections allowed a workflow to span the Assembly and other work environments rather than requiring every activity to take place in one interface.

Figure 11 shows the user-facing part of the broader software-tool inventory in Figure 7. (Background-only functionality is included in Figure 7 but not in Figure 11.) The full interface catalogue is in Appendix A (Table 4), grouped by kind of work.

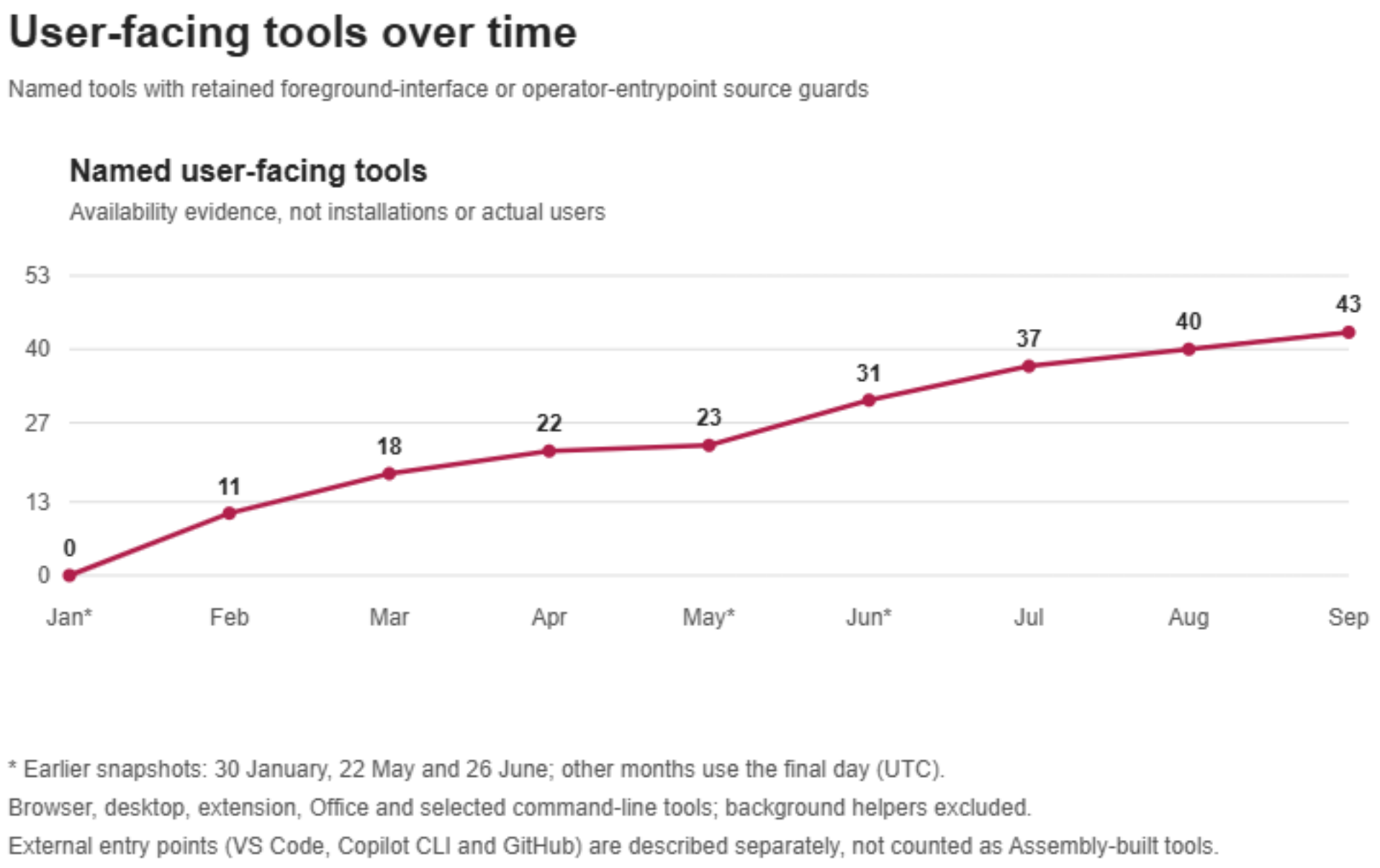

*Figure 11. User-facing tools, January–September 2026. Number of user-facing Assembly tools with an interface or command-line entry point.*

# Working with the Assembly

## Analysis

The analysis presented in this paper was based on discussions between the first three authors, after the project’s conclusion in September 2026, complemented by the iterative development of a written spec that detailed research questions, focal points and potential analyses. Two further discussions between six of the authors were then organised to support additional reflection. These are marked by collection date (post-September) and kept out of activity counts. The lead author then led the analysis. Descriptive examination of repository development (presented above) was combined with qualitative examination of the team’s building and use of the Assembly (presented below). For the qualitative account, materials selected for analysis included discussions (labelled MT for meeting transcript), contributions to the weekly Engineering Report workflow (labelled EC), and project members’ reflections, captured through interaction with a reflection agent (labelled RA). Artifact/instruction excerpts are coded AD and repository traces RT. Quotations were drawn from saved text, including cleaned transcripts, rather than original audio. Partner participants’ data and unrelated study-cohort outcomes were excluded from the analysis. Duplicate transcripts, summaries, exports and response representations were grouped rather than counted as independent corroboration.

Under the lead author’s direction, a coding assistant in VS Code supported inventories, source navigation, and comparisons. Sources were assembled to examine the relationship between the Assembly’s technical arrangements and participants’ accounts of building and using them. We included all 23 reflection records and 52 contributor-response representations. Meeting material was purposively selected through researcher-directed examinations and review, to cover spec-driven workflows, goals and shared infrastructure. These sought contrasting situations involving workflow reuse, individual and collective goal formation, storage conventions and maintenance. They included ordinary planning and review meetings alongside discussions explicitly concerned with the Assembly, retaining disagreement, difficulties and alternative practices as well as reported benefits. The combined selection comprised 22 distinct meeting accounts; one November discussion was retained separately as retrospective context. Implementation and instruction sources were selected to examine the mechanisms implicated in these accounts, particularly what interfaces read, how interactions transformed material, where changes were saved, and what guidance supported shared working.

The identification of examples and development of themes was guided by the authors’ research questions and reflections alongside accounts from these sources. We worked across relevant materials to develop broader interpretations of appropriation, coordination, awareness, and the work of maintaining shared arrangements. Following initial analysis and identification of themes, the lead author ran additional analyses using the same three separate AI-agent contexts described earlier. All received the same pack of 175 source versions: 23 reflections, 24 meeting versions, 52 surviving contributor-response representations and 76 implementation and instruction sources, selected as described above. The agent accounts were compared as alternative, overlapping readings. A and B developed seven and six provisional themes; C developed eight. Their many-to-many correspondence concerned contextual reuse, selective delegation, grounding, visibility, maintenance and work outside the repository, with different emphasis on uptake and collaborative outcomes. The cross-model review generated contextual corrections, counterexamples and proposals for greater attention to awareness and uneven participation. These proposals were used in further iteration of the analysis by the lead author, and are incorporated in the findings presented below.

The analysis presented here is organised around four overarching themes that were refined through this analysis: building shared ways of working, reconfiguring human–agent workflows, connecting intentions to tools and work, and making shared content visible and actionable.

## Positionality

The account presented is from a team examining its own work. We helped shape the technologies, working practices, categories and records that we report. Our research interests and commitments also influenced what was built, documented and considered significant. This insider position provides detailed contextual knowledge of the project’s history, practices and technical arrangements, but it also introduces limitations. Close involvement may have made familiar practices less visible or privileged the perspectives of those with greater technical ownership, seniority, continuity of involvement or participation in the analysis. Project members’ relationships to the Assembly varied by discipline, role and length of involvement, and not every project member had the same opportunity or inclination to contribute to its development or interpretation. Familiarity with repositories and coding assistants also varied, and members who were more comfortable with these tools may have had greater influence on how the Assembly was structured and maintained. The builder/insider setting, different roles, and uneven participation shape what is visible. We therefore treat repository traces, working artifacts and reflective accounts as partial and situated evidence rather than as neutral or complete representations of intention or activity. Where project members offered different interpretations, we sought to preserve those differences rather than require a single collective account.

The coding assistant that co-conducted the analysis was also situated within this environment. It read project goals and repository instructions that expressed priorities and expectations for agent behaviour. These materials were therefore not only objects of analysis but also part of the context in which the analysis was produced, potentially orienting the assistant towards particular concerns and interpretations. We did not treat the assistant as neutral or independent; its contributions were shaped by this context, its underlying model and the first author’s prompts and iterative direction.

## Building shared ways of working

The Assembly combined a repository with instructions for people and agents, conventions about where work belonged, and software that rendered files as summaries, reports and visual interfaces. The intention was a common space in which people and agents could find and change work, but making it useful also required the development of shared content, conventions and practices. In a January meeting, P4 described the underlying arrangement as “it’s ultimately just a file system with version control” for which a possible design was where “the team has their own kind of layer on top of how they structure things [...] at the moment, it’s basically empty” (Jan MT). Working with the repository necessitated ways of interacting with the technical substrate, but also the resources and habits that would make it useful. In a March meeting, P8 made this distinction directly: “the dogfooding[1] isn’t just the system, right? It’s also the practice” (Mar MT).

Discussion of shared working processes began alongside early development of the Assembly. In January, P8 proposed a two-week planning and review cadence, for the team to regularly prioritise and coordinate work but also to discuss how to work with the Assembly. P4 recognised the burden of moving all work into repository-based text and proposed using Copilot to turn documents into Markdown so as to add interesting material incrementally, to “not be too disruptive” (Jan MT). Later meetings to discuss dogfooding and storage allowed more specific questions about contribution, responsibility and conventions to be discussed. In a March meeting, P8 distinguished routine contributions from reusable workflows, asking “how do you get a meeting [transcript] into the Assembly and whose responsibility is it?”, and “when we come up with a new process, like how do we make that into something which is like shareable?” (Mar MT). Later in the discussion, P6 reported having “dropped a video in this morning of like, here’s how you uploaded a transcript to the Assembly” (Mar MT). While requiring additional work, the team’s emphasis on capturing team discussion as context drove the ongoing practice of adding meeting transcripts (see Figure 4).

In a June meeting to discuss storage, project members similarly connected technical organisation with collective understanding and buy-in. P6 argued that rearranging folders would be insufficient without “some kind of agreed rationale of what actually we’re thinking about” (Jun MT) reaching the team. Written proposals provided a basis for that negotiation: a draft storage agreement saved to Git on 7 July stated, “Conventions only work if the team owns them, so this document is a proposal to react to, not a finished decree.” Working arrangements were proposed, explained and opened up to discussion on an ongoing basis.

### *Making structure legible*

A principle from the project’s outset was that processes related to the Assembly should be human- and machine-readable: “Content in there about like how to use the Assembly, like the processes. They should just be like machine readable as well” (P4, Mar MT). This was supported through use of file formats such as Markdown that were human- and machine-accessible, but also by the structure of the repository itself, which was organised to make agents, goals and context findable, and to guide the actions of coding assistants (see Figure 12).

[1] Dogfooding refers to a practice where teams use their own developing systems as a means of learning about the experience of doing so.

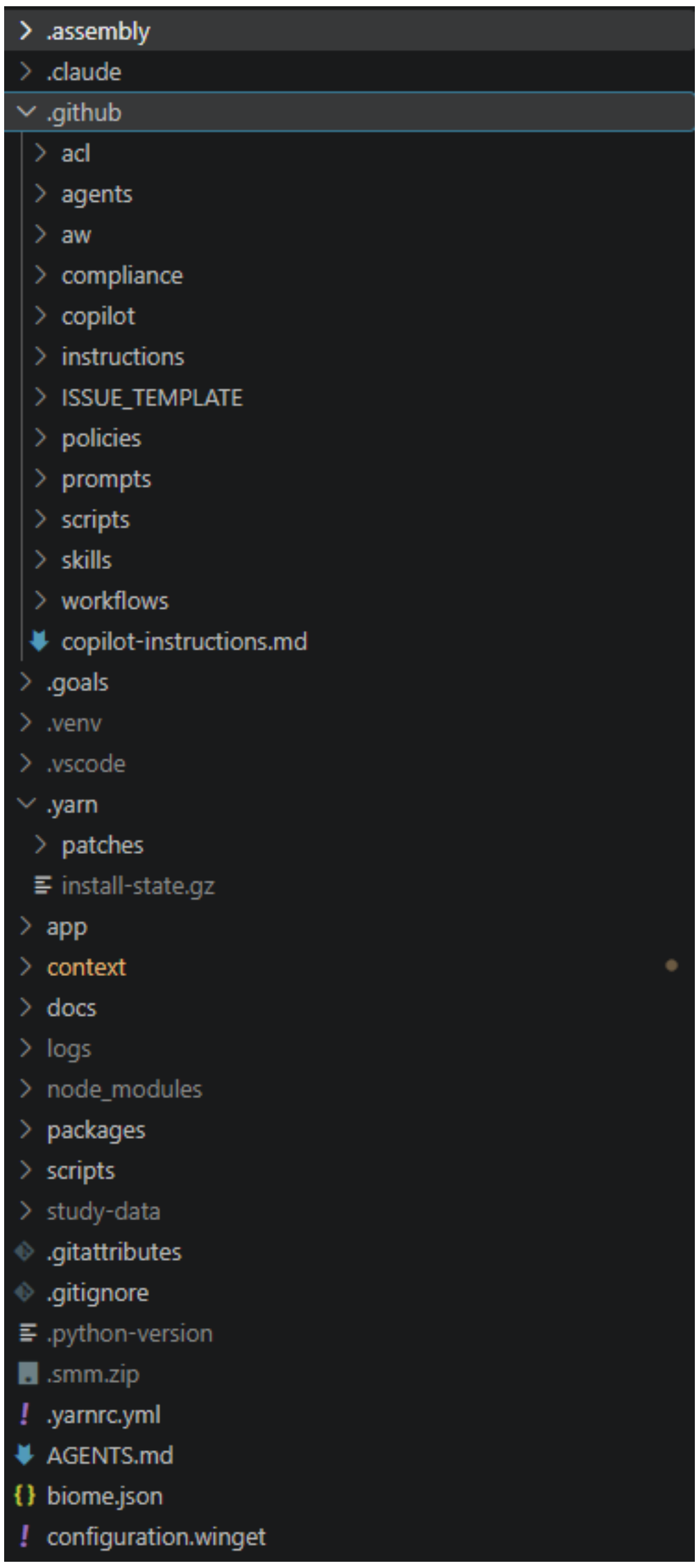

*Figure 12. Screengrab of the Assembly’s repository high-level file structure.*

However, the logic behind the organisation of the Assembly was not understood by all project members. During June and July, P6 led work on repository organisation, aiming for lightweight structure as the intended distinction to store imported materials under *context* and generated artefacts under *documents* began to break down. P8 described how their approach to navigating the Assembly meant that they did not often encounter the file structure: “I rely quite heavily on search” (Jun MT). The July storage draft mentioned above called for “just enough structure and convention that people and agents can navigate confidently — no more”. P6 reflected: “standardising feels like slow progress, and I sense I’m pushing my work on the team a little, even while it’s uncomfortable” (Jul EC).

In a July storage discussion, project members questioned whether conventions would remain workable. P2 challenged the likely success of arrangements that depended on people consistently placing material in prescribed locations: “I don’t believe systems that require people to kind of act or store in a certain way are very sustainable [in general]”, while adding that it might be “fine for us” (Jul MT). P5 raised a concern about maintaining the status of proposals as they became historical: “we’re not going to remember to, like move a proposal” (Jul MT). Yet project members also recognised the need to keep historical content in the Assembly for grounding, while distinguishing it from current versions: “there is a newer version of this, but you’re drawing on the older version, but there’s no kind of… That’s not made visible in any way” (P8, Jun MT).

P6’s proposed next steps were indeed agreed by the project team, as reported in a subsequent engineering report contribution (Jul EC), and recorded to the Assembly too: “I’ll write the convention into the agents.md in the root” (P6, Jul MT). However, these accounts show that shared ways of working required more than a common repository and readable procedures. Team members negotiated storage conventions, clarified capture responsibilities, and used discussions, documentation and examples to explain how work could be done. Readable and editable procedures provided resources for reuse, but their availability did not ensure that others understood, adopted or contributed to them. The next section examines some of the workflows that were reused and adapted within this unevenly shared environment.

## Reconfigurable Human–Agent Workflows

Reconfigurable human–agent workflows are distinct from the Assembly’s automated workflows (described above) and drew together an agent file plus specific grounding, some of which would remain relevant across multiple flows. Grounding typically included a goal, spec and linked source files. As mentioned above, one of the goals of the project was to explore ways of agent-assisted working outside of traditional knowledge work applications. These workflows provided a first example of this for the project team, which was then reappropriated in different ways to co-generate different knowledge work artefacts during the project. Here, we examine four related presentation and writing workflows as described through team discussions, reflections, contributor accounts and the artifacts involved. This allows us to examine what was retained and what changed with audience, format and the need for revision over time.

### *An initial internal presentation and related event series*

A first workflow developed by the team was to support a presentation of the Assembly in a meeting with an internal stakeholder in March. The meeting preceded a week-long event during which many presentations would be delivered, hence this was seen as an early trial that, if successful, would subsequently be reused for the upcoming meeting series.

The workflow brought together six main components. A *goal file* articulated the meeting’s intended outcome. Building on prior work (Tankelevitch et al., 2026), this made explicit the meeting’s purpose, success criteria, and anticipated challenges. A *meeting-specific spec* set out topics, source documents for grounding, and desired flow. In this case, the spec was developed via interaction with Copilot, with the goal file as context. To support AI-assisted generation of a presentation, these artefacts were complemented by the development of a *shared spec* and *agent file*, which instructed a coding assistant to create or edit a *planner JSON*. The JSON output held the slide content and presentation order as cards (similar to slides) connected by links, and was a structured data representation that an interface could render as a slideshow. The shared spec and agent file were both intended to be reusable across the meeting series; the shared spec described common project framing and presentation conventions, and the agent file instructed a coding assistant (e.g. in VS Code or Copilot CLI) to read the meeting-specific spec, shared spec, linked source material and meeting goals, and to create or edit the JSON. Shortly after this workflow was developed, a bespoke *Meeting Planner interface* was developed to display the cards, allow their content and order to be edited, add sticky notes to capture adjacent material, and play the cards as slides (Figure 13). In a June retrospective, project members described how people developed goals and specs for meetings, interacted with the agent to generate the JSON, and then adapted the resulting presentation either by further interaction with an agent or directly by editing the JSON file or working in the planner interface: “the JSON was something we could edit, but it was also something we could ask the agent to edit” (P6, Jun MT).

This arrangement shifted some of the work of preparing for meetings and presentations from producing slides to articulating meeting purpose and reviewing generated content. Retrospective accounts described using a spec to plan the interaction, not just the deck. P8 reported, “Normally we wouldn’t have a spec for a meeting, you would just do the deck” (Jun MT). This shift meant that more attention was paid to the meeting’s purpose and agenda, and less to how to adapt existing PowerPoint slides. However, the same discussion described manually converting structural, descriptive output into slide content. P6 emphasized familiarity and control: “You have to have some familiarity. It has to be in the voice that you want to present with.” (Jun MT). For a team presentation, familiarity needed to be built across speakers: “I was mostly speaking to the slides and then you were mostly doing the demo” (P8, Jun MT). These agreements tended to be made through discussion; P8 observed that “none of it is in the spec” (Jun MT).

This workflow was reconfigured for the subsequent nine meetings in the upcoming week-long event. For each one, a goal file, meeting-specific spec and planner JSON were produced. A project member edited the goal, developed a new spec with a coding assistant, and asked the presentation agent to generate or adapt the corresponding JSON. The original agent file and shared spec were reused. After initial JSONs were produced for the first meetings in this series, the process was further adapted to support reuse of content as well as of structure. P6 described asking the agent to read the new meeting’s goals and spec and suggest additions to an earlier presentation, thus deliberately “using the spec to create offsets” (Jun MT). In these cases, a new meeting brief was “like an additive process” (P6, Jun MT), prompting differences from a baseline that had already been worked through by a person. Offsets were rendered as visually distinct in the planner tool, with new slides being placed on a separate row to already existing content. The agent also added sticky notes to state their assumptions alongside the slides. The planner therefore offered space not just to view the deck, but to inspect suggested changes and their associated assumptions before deciding what to keep. These accounts describe reuse of both presentation structure and previously developed content: a new meeting brief could guide additions to an existing deck rather than require a wholly new presentation.

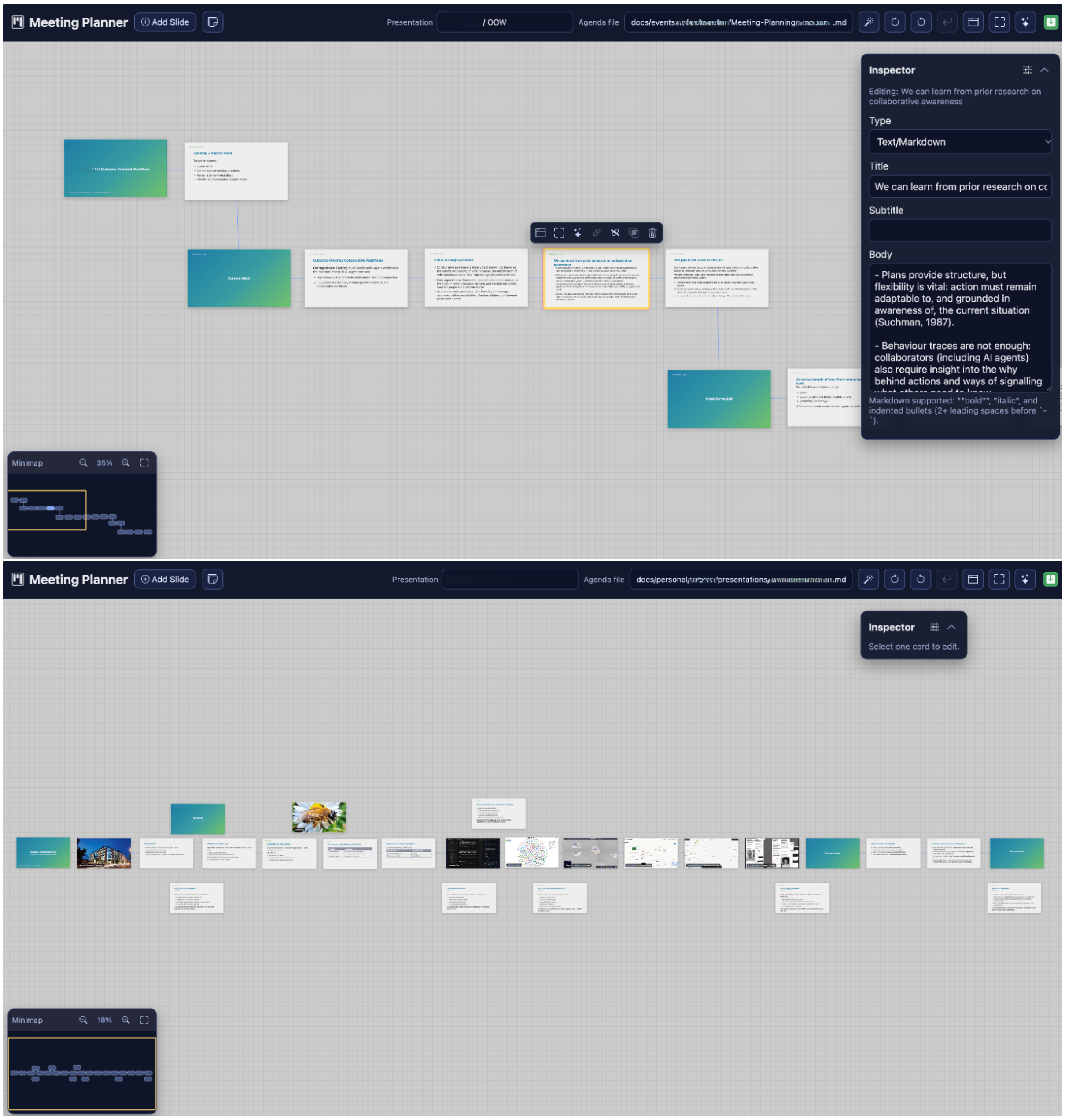

*Figure 13. Two screengrabs of the Meeting Planner interface, showing sequences of slides and an editing pane. In the lower screengrab, agent additions are suggested below the main sequence. Identifying details are redacted.*

Across three reflective discussions in June, P6 highlighted the experimental and opportunistic quality of the workflow, saying: “we don’t know whether this is a great process” and “things can seem deliberate, but actually you just kind of like… reappropriate things” (Jun MT). However, the flexibility of this practice, and the possibility to adapt it, led to it being applied to other presentation settings and then to other types of knowledge work. P8 reported: “I just basically asked the agent of VS Code to make me a new agent and workflow based on this one” (Jun MT).

### *Proposal writing adapted the arrangement*

A proposal writing workflow was developed to produce a written account of the research project’s aims and proposed work. Similar to the presentation workflow, it combined a goal, shared proposal-writing guidance, a proposal-specific spec, linked source documents and instructions for generating a separate Markdown output. The shared spec held reusable framing. The proposal-specific spec described what a particular proposal should cover, its intended audience, and relevant source material. An agent file told the coding assistant how to use these inputs. P8 described, “To do this I copied the process we had been following to build presentations, by building an agent, writing specs, creating a goal file, and generating a proposal” (Mar RA). Through this adaptation, P8 discovered the need for a shared spec in the proposal arrangement alongside the existence of the shared meeting spec in the presentation arrangement. Having the file in the repository had not made that component visible earlier.

Although the arrangement was reused, there were differences between these ways of working. The team’s presentations were often prepared close to a meeting, had a clear deadline, and would need to be spoken to. Proposals instead supported the development of research questions, plans and deliverables. They were working documents for discussion but also needed to stand alone, and therefore required more extensive, high-quality prose. Consequently, proposal writing involved repeated returns to material over several months as the project developed. In September, the Assembly contained two proposals, one explicitly marked as having four “versions”, reflecting changes to planned work. Commits were made in March, April, July, August and September, including 16 that modified existing files. Revision was concentrated more in the proposal outputs than in their specs, although the proposal-specific spec was modified in four commits and the shared spec in three. Changes to the spec included a reframing of the research contribution (in April) and updates to key source material (in August). P8 reports: “I reused an existing spec for proposal writing and updated it with recent source material, and then leveraged the existing agent to produce the document” (Aug EC). The August update also includes a switch to a new goal file, signalling an intention to move from an initial written version to an account for team decision making.

The quantity of text in a proposal made iterating with an agent qualitatively different to working with one on a presentation. P8 described distance from the underlying grounding material, attributing it to “how the agent synthesised everything (altogether at once), and the pace of iteration” (Mar RA). They nevertheless reported a benefit: “I also felt that different perspectives were included (including very recent updates), which would have been difficult to incorporate otherwise. So there are upsides to the synthesis.” (Mar RA). Over time, P8, who was the main author of project proposals, pulled back from using agent-generated text for these documents as the project progressed. In one reflection they note, “I had used this [proposal writing workflow] earlier in the year but iterated too heavily using the critical thinking agent, and ended up with workslop” (Aug RA). For the new pass, they said: “I adapted the spec, reused the [proposal] agent (with light adaptations) [to generate text], and avoided using an agent to iterate the content” (Aug RA); the proposal was instead refined through human writing. In September, P8 described: “I worked on a version of the proposal over the past couple of weeks, taking the previous version, people’s comments, and iterating largely by writing my own text” (Sept RA). The account also describes feedback in comments and meetings, and a move to Word versions for collaboration. Proposal work therefore extended across repository documents, conversation and external tools, rather than being confined to the Assembly.

Because proposals were machine readable as well as human editable, and were part of the wider ecosystem of the Assembly, existing tools such as the planner interface could also be leveraged in preparing them for team discussion. A meeting spec for a team review dated 18 May named a proposal as its source; a corresponding ten-card planner deck set out aims, research questions, phases of work, proof points and prompts for discussion. In the corresponding meeting, the team walked through the proposal’s aims and questioned and revised its framing, using the tool’s sticky notes to capture key points. This flexibility brought written planning material into a shared slide-based discussion rather than treating the proposal as finished text.

### *Position-paper writing made changes of intent a maintenance problem*

The final workflow we describe here was intended to support the writing of a position paper. Its inputs included a research goal, a shared spec providing common framing and writing guidance, and a topic-specific spec setting out the argument, audience and evidence. The topic-specific spec linked to source materials that the agent was instructed to read before drafting. The position-paper agent was instructed to “focus on intellectual contribution and theoretical framing, not progress metrics or project logistics” (Jun AD). In contrast to the project proposal, which had predetermined sections (aims, research questions, milestones, etc.) and was iterated through team review and discussion, the position paper needed to present a holistic argument that would develop through the body of the text. The paper’s structure evolved as the argument was developed, both as the lead author developed the initial body, and as other project members contributed to it. The repository records 18 modification commits to the paper between 1 June and 28 September, across five project members.

The development of the argument changed the relationship between manuscript and spec. Even early on, P8 noted that the paper had become meaningfully different from its spec. In a reflection dated 18 June, they wrote: “I notice that I do all of my thinking in the paper, but some of this could usefully reflect in the spec, or even in the shared spec or goal” (Jun RA). A separate June presentation discussion compared the two outputs: “all the iteration happened in the deck and it’s like I was saying with the paper all the iteration happens in the paper” (P8, Jun MT). However, the extent of iteration in the paper surfaced the decision of which emerging ideas should be reflected in the specs or goal, what should remain historical, and what other authors needed to understand. P8 responded by developing a separate “Relationship Steward” agent shortly after this reflection. It was designed to maintain coherence across the paper, its topic and shared specs, linked goals and drafting instructions, rather than simply generate a paper body. It was also instructed to inspect unresolved author comments added using a “//comment” convention, track requests in a separate YAML ledger, identify what needed attention, and propose coordinated changes and their order. Addition markers carrying a ledger item’s identifier bracketed inserted prose, connecting each request to additions for author review. In practice, the agent was primarily used to iterate the paper body, although one reflection (P8, Jun RA) also reports changes being propagated to the spec.

The workflow made maintaining the relationship between intent and output an explicit activity involving author requests and review. It also offered a route for contributing ideas without drafting replacement prose. P8 invited co-authors to add //comments for an agent to address if they preferred; P2 and P5 used this route, with P5 reporting “two or three comments in like a few rounds” (Jul MT). A bespoke interface, Living Layer, addressed the same broader design problem: making relationships between evolving intent and work products visible and negotiable rather than automatically forcing agreement. P8 described the new workflow in these terms: “I introduced a new workflow, with a new agent, that can be used to look for comments in papers, update related specs, act on the comments, and show that the additions are made by an agent” (Jun RA).

Reflecting on this in November, project members challenged the idea that a spec should necessarily be kept in sync with its output. P6 commented, “sometimes it’s a planning ahead document and sometimes it’s sort of a catching up and adapting based on what actual work happened” (Nov MT), while P1 described the role of a spec as “an instruction surface as well as a declaration surface” (Nov MT), which records what has happened. P2 expected a spec to be “something that I would expect to like generate when I need it” (Nov MT), treating its relevance as potentially temporary. These different interpretations position the value of a spec at point of use, rather than in alignment with an artefact. P6 asked, “I can’t decide whether or not it’s a goal that everything is always all up to date” (Jun MT).

Across these workflows, an arrangement of goals, specs, sources, agents and editable outputs were reconfigured to suit the artefact being developed. Presentation preparation emphasised audience, spoken delivery and adaptations to a worked deck. Proposal and position-paper writing involved longer revision, human development of ideas, and decisions about whether changes in an output should affect its guiding representations. These alternatives indicate reuse of a procedure without a fixed relationship between intention, spec and finished work.

## Goals connected intentions, tools and work

As described in the section about the Assembly, goals played a central role that went beyond the human–agent workflows described above. They formed part of the infrastructure but also part of team practice; the team created, revised and discussed goals regularly.

Being written in Markdown, goal files were inherently flexible in terms of the text they could contain. However, they largely followed a convention in which a GUID was coupled with a small structured header holding fields such as an owner, time horizon, status, and related goals. This was followed by a description of the intended outcome plus expected results. These shared conventions allowed coding assistants and tools to use them. Relationships between goals were expressed in the text and could also be surfaced in bespoke interfaces (see below). The resulting collection connected intentions and work without giving every goal the same scope or place in a single arrangement.

Maintaining conventions and creating relationships between goals was supported by agents. People could create and revise goals by editing files directly, but coding assistants often played a role in drafting and this supported some degree of standardisation. Agents were used to create goals that adhered to the goal format, and goal-writing agents were also developed that interacted with the user and helped structure a draft. The user could then edit the output and add detail where needed. Because agents could apply edits to large numbers of goals together, conventions could be redeveloped over time, such as the inclusion of new fields, and these could be applied to existing files retrospectively. The inclusion of relationships between goals is one example of a practice that emerged over time and this was further reinforced as the team built interfaces to display these.

However, there were also differences between goals. Most notably, they varied widely in scope, from day-long tasks to research directions. A daily goal added in June began, “Produce a demo-ready slice” (Jun AD) for a meeting that evening, and explicitly linked to a broader goal to develop the goal-agent tool. By contrast, a team-level goal whose substantive text was added in February proposed: “Develop mechanisms through which people and AI define goals together, maintain alignment, and detect divergence.” (Feb AD). In an April meeting, P2 described adding a new field to their goal files, which grouped goals into project, workstream, individual and personal goals, and supported their own interface. Sub-types of goals also followed their own specific conventions. For example, as described above, goals for meetings listed Purpose, Success Criteria, and anticipated Challenges. These goals had their own subfolder within the Assembly (other goals were organised by a project member’s name or placed in a “team” subfolder), highlighting their different status.

### *Goals themselves formed an incomplete and variable network*

Goal files were connected in various ways, from being stored in the same subfolders, as just mentioned, to having relationships expressed in their YAML headers, where both people and tools could read them.

Across retained January–September history, 170 expressions of relationships were identified between 228 distinct goal families stored in the Assembly. These used the ten header fields shown in Table 1. Here, a goal family groups versions and copies of the same goal record over time, and a relationship declaration is a header entry that names another goal. Most declarations described parent relationships, but the field names and other relationship types varied.

*Table 1. Relationships expressed between goal files, as indicated in the YAML headers.*

| Relationship expressed | Header field | Distinct declarations across retained history |
| --- | --- | ---: |
| Parent goal | parent-goal | 112 |
| Parent sprint | parent-sprint | 3 |
| Parent, alternate format | parent_id | 2 |
| Parent, nested format | relationships.parents | 6 |
| Child, expressing the inverse relationship | relationships.children | 1 |
| General association | related-goals | 19 |
| Association with named team goals | related-team-goals | 9 |
| Peer relationship | relationships.peers | 7 |
| Earlier work | predecessors | 6 |
| Replacement | superseded-by | 5 |
| **Total** | | **170** |

These relationships helped organise work without imposing rules. Links connected the goals of individual project team members to overarching team goals, and expressed how short-term goals connected to longer-term efforts. At the selected September snapshot, there were 65 normalized parent pairs across all preserved goal families. Twenty-four connected different owner labels (e.g. individual to team), while 41 connected goals carrying the same recorded owner label. 43 linked goals with different recorded time horizons (e.g., sprint and quarterly), while 14 linked goals with the same horizon. (Eight pairs could not be classified because horizon metadata was missing, conflicting or unusable.)

Related and peer links connected work in different ways, such as by suggesting the progression of work. For instance, a goal about finishing and sharing results from the first week of a challenge named the second week’s goal as a peer; the second week’s goal named both the first and third weeks. A goal about simplifying a review of state-of-the-art work named two earlier goals as predecessors; one was described as completed and the other as paused. In September, goals that had not been archived formed 11 separate but connected parent-link components, rather than a single hierarchy, and the longest parent-link chain had three edges (four goals).

Project members questioned whether all goals needed to fit one structure. In an April discussion, P6 observed that “not everything has to line up to a team goal” (Apr MT). However, efforts were made to organise goal files in ways that were consistent across the team. Archive folders were introduced in June; Figure 14 shows that, from this point onwards, an increasing number of goals were placed in directories named “archive” or “_archive”. A folder for team goals was leveraged in April as part of planning, and these were fairly stable in number once introduced, increasing to 15 in April and then to 17 in July, but with seven stored in a “draft” folder (see Figure 15).

In contrast, goals associated with the generation of specific presentations or documents (e.g. as part of reconfigurable workflows) were typically short-lived (especially when linked to upcoming meetings). These were largely moved to archives in June, and subsequent goals of this sort were connected to the team or to individuals, rather than being stored in their own folders. For non-archived goals, the mean number of goal families per individual folder was fairly constant over time, ranging from 5.14 to 7.25 across the February-September snapshots.

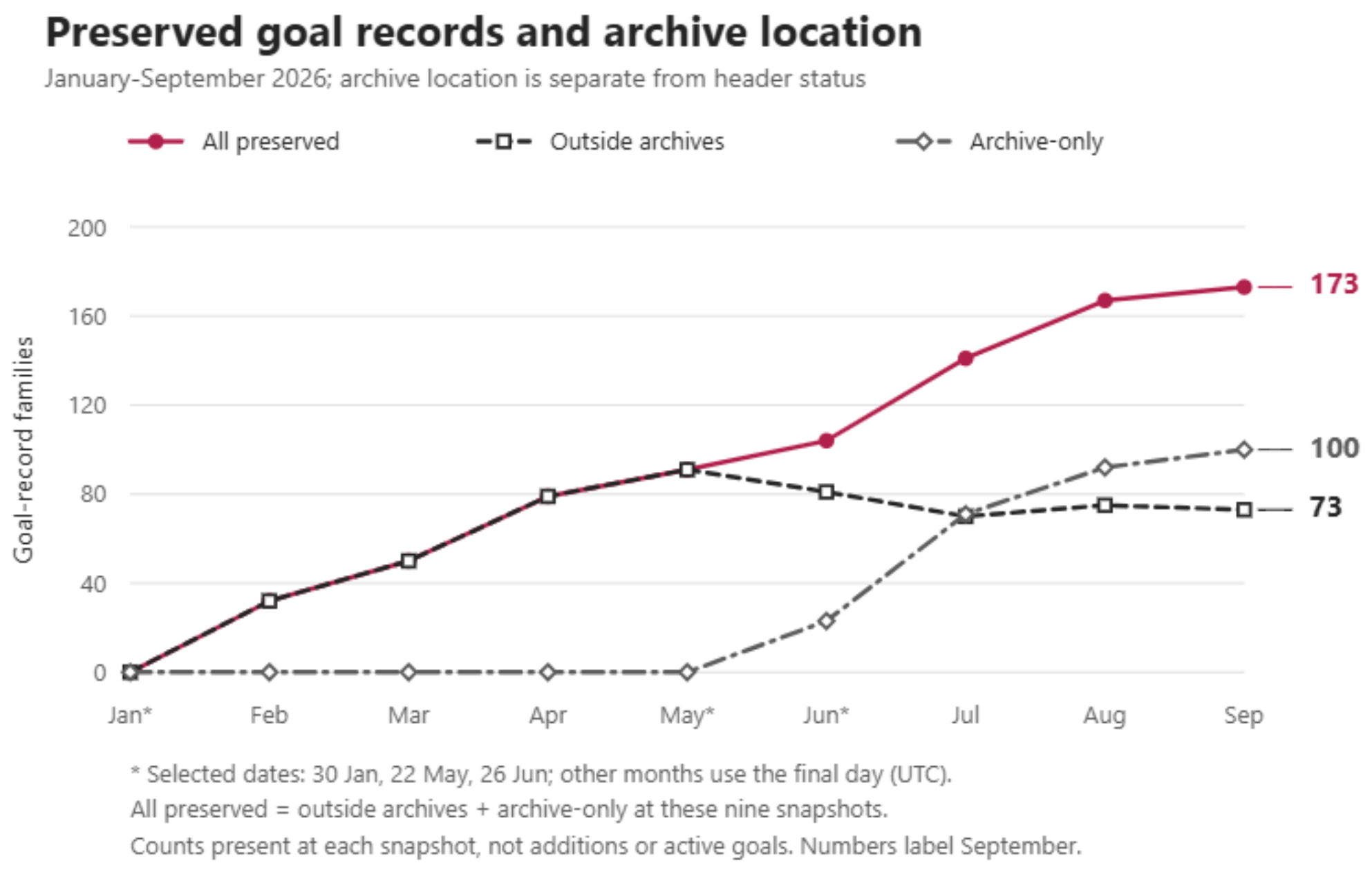

*Figure 14. Goal families by archive location, January–September 2026. Number of goal families at each snapshot, number outside of archive folders and those archived. The figure shows snapshot counts, not the cumulative number of distinct families across the study.*

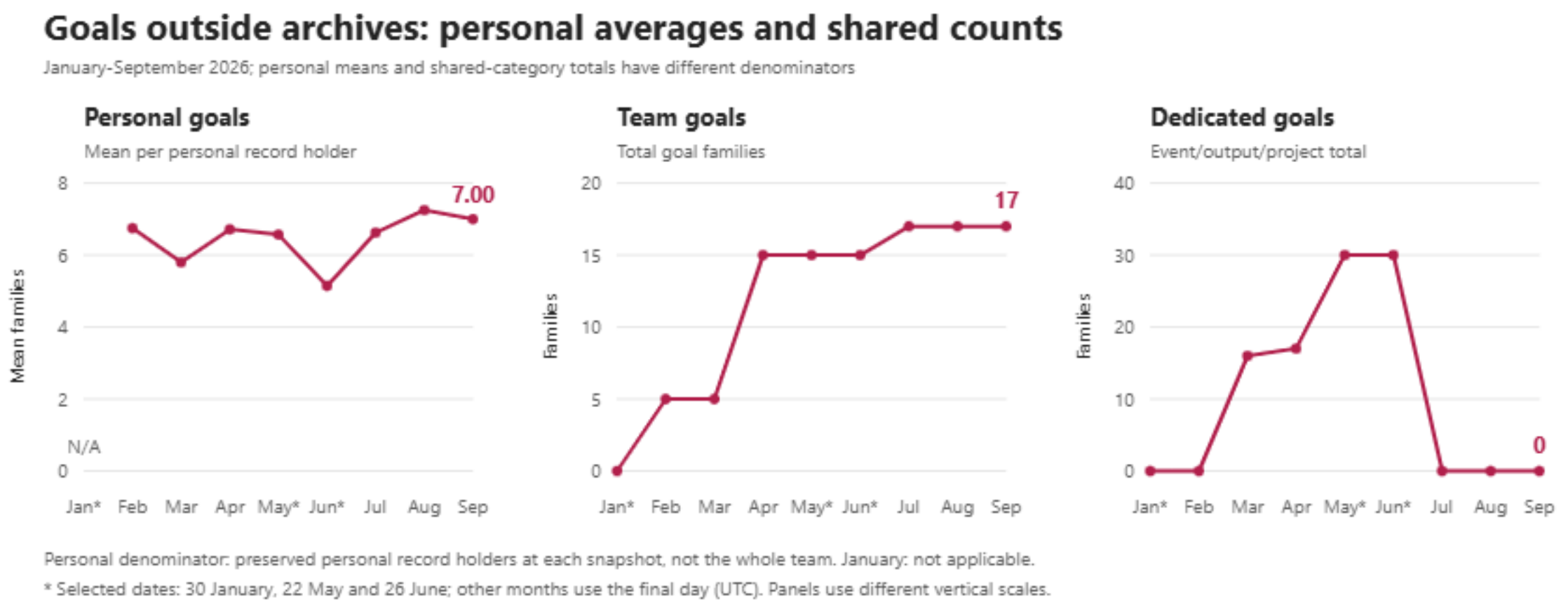

*Figure 15. Personal goal averages and shared-category totals outside archives, January–September 2026. Left: average number of non-archived goal families per individual folder at each snapshot (January has no record holders). Centre: total team-level goal families outside archives. Right: total goal families across specific, non-archived, outcome folders, such as for presentations or documents.*

While folders required the team to buy into common conventions, goal headers written in Markdown allowed flexibility. The status of a goal could be expressed in different ways, as shown in Table 2. Additional statuses, listed as ‘other’ in the table below, included abandoned, superseded, closed, archived, inactive and redundant.

*Table 2. Status declared in goal files, in the September snapshot.*

| September declared-status group | All preserved families | Outside archives | Archive-only |
| --- | ---: | ---: | ---: |
| Active / in progress | 22 | 20 | 2 |
| Planned / draft | 12 | 11 | 1 |
| Completed | 20 | 10 | 10 |
| Paused | 12 | 4 | 8 |
| Other declared status | 23 | 3 | 20 |
| Unknown | 83 | 24 | 59 |
| Conflicting | 1 | 1 | 0 |

Headers could express relationships that extended across storage locations, they could connect archived and non-archived goals, and they could link goals associated with different stages of work. For instance, at the end of September, non-archived goal families labelled as active or in progress were parents to goals marked as active (4), planned (2), completed (2), and paused (1). A child labelled as completed could record a contribution to a goal still described as underway; a planned child could describe work not yet started. However, the same pattern could also result from outdated links or status labels.

It is worth noting too that headers sometimes appeared contradictory to their storage location. For instance, at end of September, ten non-archived goals were labelled ‘completed’, while two archived goal families were labelled ‘active’. Additionally, many goals did not express relationships. 71 of September’s 173 goal families had no captured link in the registered header-relationship graph; for goals outside of archive folders this number was 21 out of 73.

Together, these findings highlight how repository structure and goal headers signalled an incomplete and changing network in which hierarchy served some purposes but was not a model for every connection. Parent links placed tasks within broader goals. Related and peer links connected work across those groups or surfaced temporal relationships. Status labels added another distinction. However, connections could also be implicit, not written down, or outdated, and a ‘parent’ label did not say whether a goal was part of another, contributed towards it or depended on it. People still needed to interpret, review and maintain the meaning of connections.

### *Tools, interfaces and agents leveraged goal file conventions*

Because of their somewhat standardised format, goal files supplied a common input to several tools. Tools built by the team included the commit-to-goal mapper, which associated saved repository changes with goals, Goal River, which displayed those associations as a timeline, and Goal Provocateur, which supplied AI-generated provocations alongside a card view of goals. Goal-writing and goal check-in agents also relied upon the shared format. P7 developed a questioning and feedback agent based on Objectives and Key Results (OKR), a goal-setting format that pairs an objective with explicit success criteria, which was tried by other project members. A goal-laddering canvas developed by P6 showed how more specific goals related to broader ones, and was used to run some of the project’s regular sprint kick-off and wrap-up meetings. Project members had different opinions over which goals should be visible to the whole team, and built interfaces that organised goals in different ways: “it doesn’t feel like everything should bubble up top because that would just be quite overwhelming” (P2, Apr MT).

Keeping goal files useful required ongoing work and sometimes repair. P6 noted that “renames can change visible connections and need regeneration” (Jun EC), and reported using team chat to resolve the placement of non-goal material in the goals folder, which they thought might confuse agents reading the folder. In August, P8 extended links between individual and team goals with milestones and people filters as part of the development of a new interface, but in doing so affected tools developed by P6 and P2: “parent goal changes were not supposed to be destructive - only additive - but they did mess up someone else’s tool” (Aug RA). They reported removing the parent-goal mappings after they disrupted P6’s existing mappings, while retaining the interface (Aug EC).

While interfaces could be designed to reliably surface elements of goal files, coding assistants using goals as context did not always act as expected. P8 asked an agent to write a pull request to check in a version of a proposal, but the “agent rewrote it, judging its rewrite according to a goal in the Assembly. However, I didn’t want it to be rewritten […] it took a few back and forths to submit the PR as written” (Sept RA). Agentic action could, in one sense, align with goals, yet still be misaligned with user expectations.

### *People still had to work out and discuss their goals*

Goals were not fixed, as indicated in the different descriptors applied to them. They could be superseded, become redundant, or be paused. They were also not always kept up to date, and collective processes to set them and maintain them were hard to establish. Discussions of goals were regular, but updating the files themselves was less consistent. Thus, descriptions of what people intended to do were also often reported in meetings, and this was seen as more reliable than the goal files themselves. Project members also felt this process was essential to shared understanding. In a May discussion, they discussed the value of thinking through and expressing goals and questioned whether automatic extraction of goals by AI models could do the same work. P6 worried that, “if AI is just automatically inferring, then you are bypassing the articulation of goals” (May MT). P2 instead proposed supporting meetings where goals were already being discussed, with an agent prompting people to notice divergence, consider other perspectives and clarify agreements. The opportunity was to work “where people are already collaborating and we can make those conversations more thoughtful” (May MT). An attempt to use AI to support goal formation in April saw P8 use an agent to draft team-level goals from existing proposals, then iterate on the results. The result omitted a goal concerning reflection on the team’s own work, which became apparent when the set was imported into Figma and used to support team discussion: “The missing goal was identified in our team discussion - the visual layout of Figma plus the discussion about our goals helped identify it” (P8, Apr RA). Choosing what to keep, checking for gaps and discussing responsibilities were all part of working on goals. In an April reflection, P8 said, “AI could not make the final call on the goal - I needed to do this” (Apr RA).

In summary, goal files followed shared conventions that let tools and agents use them, while varying widely in scope and supporting personalised tools and views. However, a common format did not guarantee compatible writeback or correct interpretation. People still had to articulate and review goals, decide which connections to keep, and mediate how they shaped agentic behaviour.

## Tools made shared content visible and actionable in different ways

The Assembly offered the possibility to create different, bespoke, ways to view the same underlying material. Interfaces selected and arranged goal files, research documents, specs and activity records for different purposes. In doing so, they highlighted some connections, obfuscated others, and sometimes let people or agents propose or change the connections.

### *Common material supported different representations and interactions*

We have already described how documents could be rendered as presentations to ground discussion in meetings. Another example of text being displayed differently was a flow chart generated by P6 to depict the relationships between concepts described in a literature review by P8. These different representations supported sensemaking, both individual and collective, of concepts, research questions, and project aims described in singular documents. As the Assembly grew to hold more material, views were rendered that drew together content *across* files. P6 developed a Design Canvas that brought together Experience Outcomes and Frictions described in documents added by P2, with Principles, Proof Points and System Components described in documents added by P8, plus Vocabulary to describe key concepts drawn from multiple documents. These were arranged into groups by first the tool and then by P6; the clusters are shown in Figure 16.

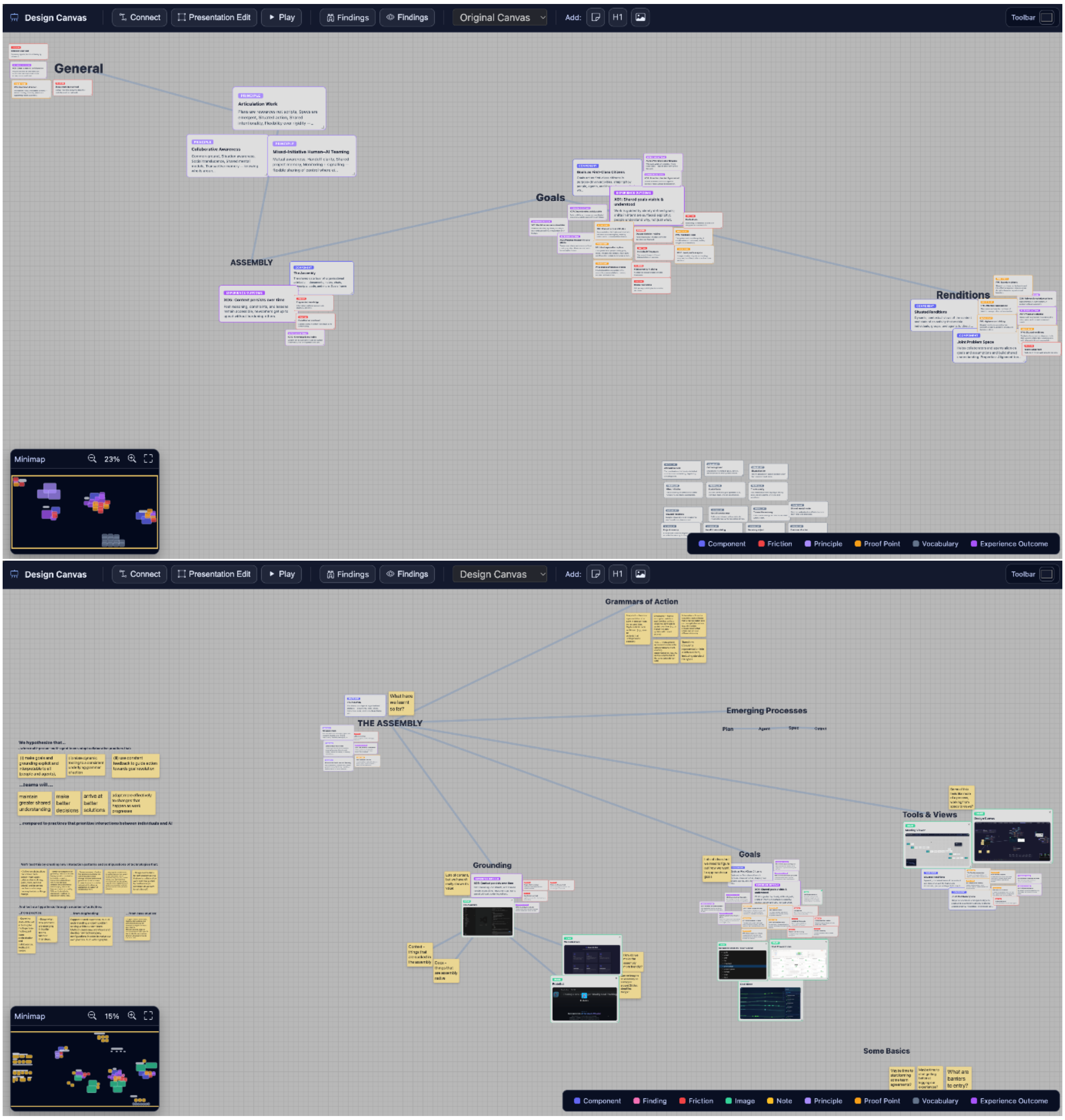

*Figure 16. Two screengrabs of Design Canvas, showing initial concept groupings (top) and then revised groupings augmented with sticky notes (below).*

Views and automated reports also offered ways to become aware of others’ work. In April, P6 described how the commit browser helped them gain “a better idea of what other people are doing” without working through repetitive agent commits (Apr EC). In a June discussion, P8 described the engineering report as beginning to “proactively pull out things that I should know about”, including connections to colleagues’ work” (Jun MT). These accounts suggest that making selected activity easier to inspect, or actively drawing attention to it, could support awareness beyond the immediate task. This visibility was nevertheless partial. A July reflection records limited awareness value from the Assembly that week, with awareness instead arising through in-person discussions and other communication channels (P6, Jul RA). September correspondence also exposed a difference between apparently limited repository activity and work underway: P5 reported, “I’ve yet to push my changes!” (P5, Sept EC). What became visible therefore depended on how work was saved and shared, which parts of the repository a report inspected, and how information reached particular people. Tools were redeveloped over time to try to support visibility. In July, P6 described using an LLM to regenerate the JSON underlying two Goal Canvas visualisations when updating them (EC). By September, the Goal Canvas host included an adapter that could redirect requests for saved goal-relationship JSON to a live relationship API, retaining the file as a fallback (RT).

As mentioned above, different goal tools also provided various views of goal files. P6’s views showed goal relationships as hierarchies and networks, and a Save View action allowed these to be captured over time. P2’s goal canvas displayed team goals in a reference row and supported the creation and editing of sprint goals. Card positions determined the relationship type; peers were positioned horizontally, parent-child relationships were expressed vertically. Moving cards could therefore change the relationship recorded in the underlying goal files. P8’s alignment interface connected individual goals with team goals or milestones, and included a Sync action to save parent and project-scope metadata to the goal files. The interfaces addressed different questions, such as how goals related, what to do in a sprint, and how individual work connected to shared aims, and they saved different kinds of changes. They also made different relationships visible. At the September snapshot, six distinct goal pairs linked in P2’s saved canvases had both endpoints in P6’s saved relationship dataset. P2’s canvases recorded four as parent–child relationships and two as peers; P6’s dataset recorded four of these pairs as “related” and contained no direct edge for the other two (Sept RT).

Together, the analyses show that the tools did not simply display common context. They *selected* which material belonged together, *classified or inferred* what connections meant, and *saved* changes in different places. The same goals could have different relationship types in different views. Notes could develop alongside an unchanged document. The repository supported several ways to work with the same material, but this did not guarantee that meanings stayed consistent. And, as different views could select different records and apply different writeback rules, common files did not necessarily ensure shared meaning, freshness, or compatibility.

### *Different tools leveraged similar features*

While tools were built for specific purposes and often to suit individual project members, some features were repurposed across the interfaces that were designed. Sticky notes were added to the Meeting Planner in March; these resembled functionality already present in the Design Canvas in February. Conversely, the Meeting Planner had a Play feature in February; Design Canvas playback was added in March. The Save View feature added to P6’s goal viewer in June was adapted from the Design Canvas, where snapshots of different Design Canvas boards could be captured and revisited over time from April (two are shown in Figure 16). This indicates the emergence of common features that were useful for working with the underlying context, such as building bespoke views, adding contextual information, and capturing this at key moments. Reuse was an explicit design aim: in a July contributor response, P6 described adding “two reusable capabilities that any canvas can now adopt: a Notes layer and Zoom” (Jul EC).

### *Maintenance relied upon expertise and wider context*

Although human- and machine-readability was a key principle of the Assembly, saved files did not contain all the knowledge needed for its maintenance. In an April engineering-report response P4 explained, “I was just making sure that the agentic workflows had the lockfiles generated. This is an undocumented flow that needs to happen when changing the yaml” (Apr EC), and in July, P6 reported that “canvases are now lighter and updatable, but depend on the JSON staying in sync, which is why regeneration is an explicit LLM step” (Jul EC). Maintaining a resource could therefore depend on other coordinated changes. Connections also constrained repository reorganisation: in the July storage discussion, P6 said, “I’m not proposing renaming it or anything because it’ll probably break a bunch of links and things” (Jul MT). Later that month, P6 reported, “I’ve fixed references as I go, but old bookmarks may break” (Jul EC).

In another example of maintenance, P8 reported, “The engineering report hasn’t run for the last couple of weeks and I haven’t been able to figure out why” (May EC). P8 later described attempting to reorganise its authentication following P4’s advice that personal access tokens were no longer needed. Although P8 credited the agent (“AI did everything and I accepted its suggestions”; Jun RA), their reflection also described trial runs and human-supplied context: “The eng report took a few trial runs but we were able to get there. I needed to provide info to the agent that it did not otherwise have.” (Jun RA). Developing good specs also relied on human knowledge and checking: “It [the coding assistant] misunderstood which paper I was referring to when I mentioned [P6’s] design spec. I found it in the assembly and specifically pointed to it to correct the mistake” (P8, Jun RA).

Maintenance was tied to builders’ expertise, experience and knowledge of component relationships. This was brought in even when those with less technical expertise undertook repair; agent assistance was combined with knowledge and context supplied by people. Human-readable files and agent-accessible structures supported this work, but sustaining it meant recognising dependencies, supplying missing information and checking the consequences of changes.

# Discussion

## Infrastructuring human–agent collaboration

Our experience of building and using the Assembly illustrates how sustaining human–agent collaboration involves more than making information persistently available to people and agents. Goals, specs, agent instructions, source materials and generated outputs provided resources through which work could be organised and developed, but their usefulness depended on the practices through which participants established, interpreted and maintained relationships between them. This resonates with Star and Ruhleder’s (1996) account of infrastructure as relational and embedded in practice, and with Pipek and Wulf’s (2009) understanding of infrastructuring as an ongoing accomplishment spanning design, use and appropriation. It also connects with CSCW research on coordination mechanisms (Schmidt and Simone, 1996), ordering systems (Schmidt and Wagner, 2004) and evolving artefact ecologies (Bødker and Klokmose, 2012), which demonstrates how cooperative work depends on interconnected artefacts and practices rather than isolated technological resources.

The Assembly provides a situated account of how agentic capabilities participated in the development of such arrangements. Participants appropriated existing workflows, connected shared representations to new interfaces and experimented with developing related artefacts together. These activities enabled working arrangements to evolve without specifying every use in advance. Yet the same flexibility introduced dependencies, interpretive ambiguities and questions of authority that could not be resolved through machine readability alone. The Assembly thus illustrates how infrastructuring extends to the continuing configuration of relationships between representations, tools and collaborative practices, including the coordination and maintenance work required to keep these arrangements useful as purposes change.

## Shared representations and the development of intent

A central finding was that persistent representations supported the development of intent without fully specifying or stabilising it. Goals and specs could articulate intended outcomes, guide agent actions and connect generated artefacts to their underlying purposes. However, intentions often developed through producing material, examining results, revising representations and discussing emerging ideas with collaborators.

This distinction between information availability and shared understanding is well established in CSCW. Bannon and Bødker (1997) argue that common information spaces are accomplished through the situated work of making information meaningful across different perspectives and activities, while Suchman’s (2007) account of plans as resources for situated action challenges the assumption that formal representations fully determine subsequent activity. The Assembly’s goal and spec files provided resources for coordination, but their meaning, current relevance and implications for action still depended on interpretation and negotiation.

The changing role of specs illustrates this particularly clearly. Across presentation, proposal and position-paper workflows, specs could guide the initial production of material, document earlier decisions or provide instructions. As writing progressed, however, a position could be developed through revisions to the manuscript itself, raising questions about whether its spec should be updated to reflect emerging ideas. Participants questioned whether synchronisation was always desirable. An earlier spec might remain useful as a record of the reasoning that informed the work, even when it no longer described its current direction. This resonates with Lee’s (2007) account of boundary negotiating artefacts, whose roles and meanings develop through collaborative activity.

Shared representations also supported different interfaces and forms of engagement. Goal files became resources for timelines, goal-laddering views and other tools, while proposals and literature-review materials were reorganised into visual arrangements for discussion. Such transformations made different aspects of the material available for interpretation, but did not themselves establish collective agreement. For example, an omission in AI-assisted drafting of team goals became apparent through visualisation and subsequent team discussion. These examples recall Star and Griesemer’s (1989) account of boundary objects, which can support different local interpretations while remaining resources for cooperation. They also demonstrate why shared representations cannot substitute for the activities through which collaborators negotiate their significance. Shared representations could additionally support partial awareness without establishing alignment. Awareness depended on what was captured and surfaced, as well as how people interpreted and supplemented those traces.

This has implications for agent-readable context. Research on agent memory and retrieval demonstrates increasingly sophisticated approaches to storing, organising and relating information (Packer et al., 2023; Edge et al., 2024; Xu et al., 2025; Jiang et al., 2026). However, the Assembly’s experience suggests that retrieving relevant information is not equivalent to establishing its present significance or authority. As materials accumulated, participants encountered superseded documents, uncertain file status and relationships whose purposes were difficult to reconstruct. The challenge was not simply to preserve more information, but to understand which representations should guide current activity, which documented earlier decisions and which required renewed interpretation. This also resonates with empirical research showing that persistent agent instructions evolve, require maintenance and do not necessarily improve performance merely by being available (Chatlatanagulchai et al., 2026; Shanto et al., 2026; Gloaguen et al., 2026).

## Appropriation and the reconfiguration of relationships

The Assembly’s reusable workflows illustrate how agentic flexibility emerged through configurations of interconnected resources rather than the adaptability of any single tool. The original presentation workflow combined meeting goals, specs, reusable instructions, an agent definition, linked sources, generated JSON and an editable planner interface. Its reuse across meetings involved retaining some elements while changing others. Adapting the arrangement for proposals and position papers required further changes to guidance, formats, agents and revision practices. Participants were not simply executing predefined workflows, but using existing configurations as resources for developing new ways of working.

These adaptations resonate with Dourish’s (2003) account of appropriation and with Pipek and Wulf’s (2009) understanding of infrastructuring as continuing design through use. They also connect with Bødker and Klokmose’s (2012) account of artefact ecologies, in which introducing or modifying one artefact can change the roles of others. Recent HCI research similarly explores malleable workspaces and the reuse and recombination of collaborative workflows (Chen et al., 2026; Zhou et al., 2026). The Assembly complements this work by showing how reconfiguration occurred through the ongoing appropriation of a shared environment, including its file conventions, agent instructions, interfaces and collaborative practices.

However, flexibility and dependency were intertwined. Shared goal conventions enabled multiple tools to operate on common representations, but changes made to support one interface sometimes disrupted tools developed by others and had to be reverted. Participants needed sufficient understanding of existing arrangements to adapt them without undermining other activities. This reflects the interconnected nature of coordination mechanisms and ordering systems described by Schmidt and Simone (1996) and Schmidt and Wagner (2004), while highlighting the consequences of making such arrangements more readily modifiable through agents.

Reconfiguration also crossed the boundary of the Assembly. Accounts described arrangements spanning Word, Figma, meetings and paper, sometimes as workarounds and sometimes as a deliberate division of labour. Working elsewhere was therefore not necessarily rejection or incomplete adoption of the Assembly. Curation could include deciding which connections to build, which activities to leave outside the environment and when maintaining a bridge between tools was worthwhile.

These findings point towards a broader opportunity for human–agent collaboration. Agents can potentially reduce the practical effort involved in interpreting heterogeneous materials, adapting existing configurations and establishing connections that were not anticipated when those materials were created. This suggests that agentic capabilities may expand the configurations that collaborators can construct and explore, while making the consequences of those configurations increasingly important. In these arrangements, representations could function not only as documents interpreted by people, but as data and instructions for agents capable of modifying other artefacts. Judgements about a representation’s status and relevance therefore also concerned the authority and possible consequences of subsequent action.

## Relationship curation as a site of design

Across these examples, what mattered was not simply the availability of individual artefacts, but the relationships through which they became useful for collaborative work. Goals could guide specs, specs could inform generated outputs, and those outputs could become resources for further revision and discussion. Yet these relationships were neither fixed nor uniform. Their significance depended on the purposes they served, how they changed over time and what subsequent activity depended upon them.

As illustrated in Figure 17, the Assembly offered examples of three forms of relationship change: adapting existing configurations for new purposes, establishing new connections between shared representations and tools, and exploring reciprocal revision between related artefacts. The first two were evident in selected reused workflows and implemented interfaces, although evidence of wider shared use was uneven. Some arrangements supported individual exploration rather than becoming established collaborative resources. Experiments with the Relationship Steward and Living Layer investigated how relationships between evolving manuscripts, specs and instructions might be made visible and negotiable, without establishing reliable autonomous maintenance across them. Together, these examples suggest that relationships themselves can become a site of purposeful design in agent-supported knowledge work.

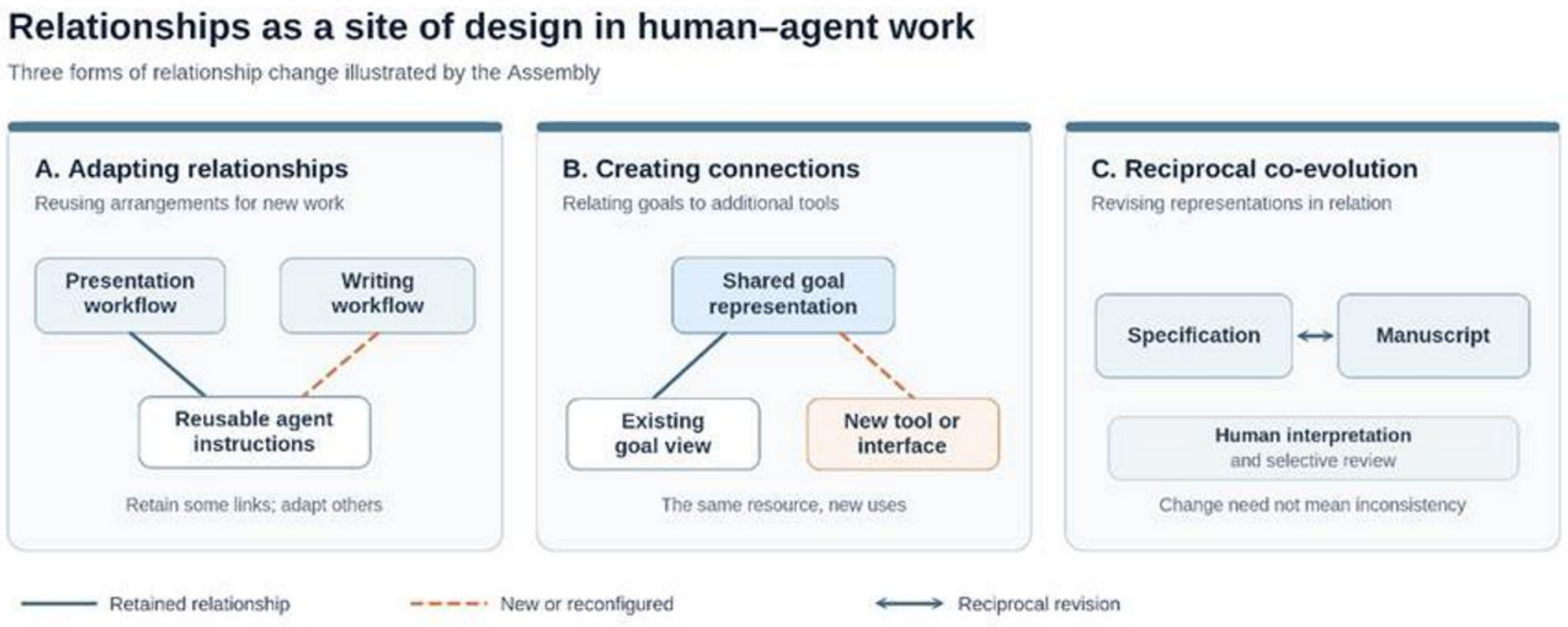

*Figure 17. Three forms of relationship change illustrated by the Assembly. Curation can include preservation, revision, or allowance of divergence.*

Notably, not all relationships require the same treatment. Some are operational dependencies, where changes to a file structure, schema or instruction may disrupt connected tools. Others are interpretive, where differences between representations may reflect developing intentions rather than errors. Still others are social, involving commitments, responsibilities and understandings negotiated between collaborators. We use *relationship curation* to describe the situated work of judging which relationships should be preserved, revised, renegotiated or allowed to diverge. A broken dependency may require repair, while divergence between a manuscript and its original spec may represent productive development. Similarly, changes to shared goals may call for discussion rather than automatic propagation. A representation can remain useful precisely because its historical status is understood, rather than because it has been updated to match the latest version of another artefact. This includes judging what kind of consistency matters for a particular activity, whose intentions or commitments a representation expresses, who may authorise a change and what subsequent work depends on it. Deliberate divergence must therefore be distinguished from unnoticed drift (see also Lindley et al., 2026). Curation involves making these possibilities interpretable and deciding whether the difference matters for the activity in question, rather than treating consistency as the desired outcome.

Relationship curation also extends the concerns of research on human oversight. Dhanorkar et al. (2026) characterise oversight as distributed across planning, monitoring and review, while research on agentic software development highlights the continuing importance of expertise and control over consequential actions (Huang et al., 2025; Wu et al., 2026). The Assembly suggests that oversight can additionally concern the arrangements on which future agent actions depend. An agent may correctly follow an available instruction even when that instruction no longer reflects collaborators’ intentions. Equally, automating the production of a representation may bypass valuable collaborative activity, as participants questioned whether extracting goals automatically from meeting transcripts would remove an opportunity to articulate and negotiate them together. Relationship curation therefore concerns not only whether a representation is current, but whose interpretation it embodies and what actions it authorises. An instruction or goal can remain current and relevant without granting an agent permission to revise an artefact connected to it.

Several design opportunities follow. Systems could make dependencies between shared resources more visible, distinguish active guidance from historical representations, and support assessment of the likely consequences of proposed changes before they propagate. Agent-supported revision could make differences between related artefacts inspectable while allowing people to decide whether they warrant synchronisation, reinterpretation or deliberate divergence. In other cases, agents might better support the conversations through which collaborators negotiate goals and commitments than attempt to maintain those representations autonomously.

The broader implication is that agentic systems may make relationships between the heterogeneous materials of knowledge work more open to construction and change. Realising this potential involves more than automating the production or maintenance of representations. It requires supporting people in understanding and shaping the evolving arrangements through which collaborative work is accomplished.

## Limitations

This paper examines one experimental environment within one multidisciplinary research team. Its findings concern shared working practices, a connected presentation and writing lineage, goal work, and maintenance of resource dependencies. These accounts illuminate particular trajectories and tensions; they are not a census of all Assembly activity or representative of knowledge work more broadly. We cannot establish productivity benefits, comparative system performance, or broader infrastructural effects.

The authors’ overlapping roles as researchers, designers, users, and interpreters provide close contextual access while creating risks of retrospective coherence and selective attention. Our research interests shaped what was built and recorded, and the surviving materials do not provide a complete account of activity or intent. Repository records establish what was saved and changed, not every interaction or when the underlying work occurred. Project member reflections and discussions provide situated accounts rather than independent verification of outcomes.

Participation and uptake were uneven across disciplines, roles and periods of involvement. Approximately eight months of use (February–September 2026), following a month of initial building, provides a window into repeated appropriation, evolving conventions and recurrent maintenance, but not the longer-term institutionalisation associated with mature infrastructure. We therefore make claims about processes of infrastructuring rather than the Assembly’s status as durable infrastructure.

## Conclusion

Through a longitudinal study of the Assembly, we have examined how a collaborative human–agent environment was developed, appropriated and sustained through everyday collaborative knowledge work. Our findings show how shared practices, reusable workflows, goal representations and ongoing maintenance became intertwined as people worked with agents and one another. Viewed through the lens of infrastructuring, these activities reveal that supporting human–agent collaboration involves more than providing shared resources or capable agents. It requires continuing work to make technical arrangements, representations and collaborative practices useful together, particularly as purposes and circumstances change.

The Assembly also points towards a broader design opportunity. Agents may make it easier to establish and reconfigure relationships across the heterogeneous materials of knowledge work, expanding the ways in which people can organise collaborative activity. Realising this potential, however, requires relationship curation and human judgement about how these arrangements should evolve. Rather than treating coherence as an end in itself, we suggest that collaborative AI systems should support people in shaping and reshaping the relationships through which work is accomplished.

## Data availability

The data analysed in this study comprise repository records, meeting transcripts, engineering-report contributions, project members’ reflections and working artefacts from a single research team’s own work. These contain identifiable information about colleagues and internal projects, and participants consented to their use in analysis and publication but not to public release. The underlying data are therefore not publicly available. Source code for the Assembly is not publicly available.

## Use of AI tools

AI tools were used in two ways in this work. First, as part of the research method: a coding assistant in VS Code supported inventories, source navigation and comparisons under the lead author’s direction, and further analyses were run in separate model contexts, as described in the Analysis section. Their outputs were treated as alternative readings and checked by the authors against saved records. Second, Copilot was used to support editing of parts of the manuscript. The authors reviewed and edited all AI-assisted content and take full responsibility for the paper’s content, interpretations and citations.

# Appendix A. Agent and Tool Catalogues

*Table 3. Historical agents grouped by primary intended role. Names and roles come from in-window definitions. Each agent is listed once, although its roles may span several themes.*

| Agent | Intended role |
| --- | --- |
| **Goal management** | |
| Goal Check-in | Review goals and recent work and support goal-setting conversations. |
| Goal Check-in (OKR experiment) | Review goals using an experimental objectives-and-key-results approach. |
| Goal Relevance Analyzer | Relate repository work and knowledge to explicit goals. |
| Goal Achievement & Delegation Review | Review evidenced goal progress and opportunities for agent delegation. |
| **Ingestion and context management** | |
| PDF Ingest | Convert selected academic PDFs into repository Markdown. |
| Figma Ingest | Import Figma/FigJam material into repository documents; earlier import-focused definition. |
| Figma Read/Write | Read Figma/FigJam content and write repository material back to Figma. |
| Knowledge Graph Builder | Set up document collections, source rules and GraphRAG indexing. |
| Canvas Scout | Find and index repository material relevant to a design canvas. |
| **Content generation and meeting planning** | |
| [event name redacted] | Prepare and revise [event name redacted] meeting specs and presentation decks. |
| [project name redacted] | Prepare collaboration meetings and planning material for the [project name redacted] workstream. |
| OOW Presentation Planner | Prepare spec-guided presentations for different audiences and meetings. |
| OOW Proposal Planner | Draft and revise a research proposal using specs, goals and supporting material. |
| OOW Position Paper | Draft and revise a position paper against goals, literature and specs. |
| OOW Research Output | Draft and revise spec-guided research outputs beyond position papers. |
| **Literature and research curation** | |
| Literature Pipeline | Coordinate paper ingestion, curation and synthesis agents. |
| Literature Curator | Assess and summarize literature for the research project. |
| Literature Synthesizer | Connect findings across curated papers and identify themes and gaps. |
| Synthetic Research Agent | Find and structure academic research on simulating people. |
| Synthetic People Commercial Agent | Research commercial services that simulate people. |
| Collab-SotA Research Agent | Research collaboration tools and maintain structured evidence for the CORE library. |
| **Analysis and critical thinking** | |
| Critical Thinking Companion | Examine assumptions, evidence, alternatives and implications. |
| CG/JPS Conversation Analyst | Analyse saved conversations using Common Ground and Joint Problem Space concepts. |
| research-explorer | Discuss research ideas, develop toy examples and plan implementations. |
| Research Question Relevance Analyzer | Relate repository evidence and work to research questions. |
| **Reflection and interviews** | |
| Assembly Reflection Interviewer | Interact with a project member about a particular experience of using Assembly. |
| Weekly Reflection Interview | Conduct a weekly reflection grounded in engineering reports and contributor comments. |
| Collaboration Needfinding Interviewer | Interview a person about collaboration experiences and unmet needs. |
| **Coordination and maintenance** | |
| Workstream Coordination Brief Facilitator | Elicit and locally register a participant-confirmed workstream coordination brief. |
| SMM Team Agent | Update shared-mental-model beliefs and coordinate questions with the team; an internal subagent. |
| OOW Relationship Steward | Check alignment among goals, specs, papers and agent instructions. |

*Table 4. User-facing tool catalogue, grouped by kind of work.*

| Tool | Interface | Intended role |
| --- | --- | --- |
| **Tools for goal management and planning** | | |
| Goal River | Generated browser view | Visualize goal progress as a flowing commit timeline. |
| Goal Provocateur | Generated browser report | Surface assumptions, tensions and contradictions in goals. |
| Goal Agent quality-gated authoring | Command line | Develop goals using deterministic scanning, quality gates and output rendering. |
| Goal Canvas | Browser | Plan sprint goals against stored Assembly goals in canvas interfaces. |
| Goal Conversations prototype | Browser | Capture live conversation, extract goals and organize notes locally. |
| Team Goal Alignment | Browser | View and edit draft team/individual goal alignment and milestones. |
| OKR Workbench read-only diagnostics | Generated browser report | Read and lint goals, compare readers and generate ownership/metric pages. |
| Transcript-to-goal extractor | Browser | Generate candidate goals and an inbox from conversation records. |
| Goal achievement and relevance review | Browser | Review evidence and goal relationships through a dedicated interface. |
| Sprint Planner | Browser | Plan sprint work in an interactive planning surface. |
| Team Goal Viewer | Browser | Build and inspect a view of team goals and their relationships, and check changes to those relationships. |
| **Tools for ingestion and context management** | | |
| Graph explorer | Browser | Inspect indexed document graphs and their relationships; the GraphRAG backend is not counted as another interface. |
| Office document ingestion | Office task pane | Extract Word/PowerPoint document content into the knowledge substrate. |
| Teams and Stream record export | Command line | Export communication records and meeting transcripts. |
| Repository content workspace | Browser / desktop | Browse and organize repository content through Assembly host surfaces. |
| Meeting Timeline | Browser | Navigate meetings as a chronological timeline. |
| Meeting Transparency map | Browser | Explore the structure/transparency of meeting records. |
| **Tools for content generation and review** | | |
| Dynamic UI canvas | Desktop | Arrange and interact with dynamic workspace cards. |
| Markdown document authoring | Browser | Edit repository Markdown through standalone or embedded rich-text interfaces. |
| Living Layer | Browser | Review repository Markdown against a spec or goal through situated interaction. |
| Meeting Planner | Browser | Author linked slide/card sequences with visual planning controls. |
| Design and Proposal Canvas | Browser | Organize authored research/design/proposal material in spatial card layouts. |
| **Tools for literature and research analysis** | | |
| CORE collaboration-tooling research library | Browser / command line | Curate and explore research on collaborative orchestration tooling. |
| Synthetic Agent Research Explorer | Browser / command line | Curate and explore the synthetic-agent research library. |
| CG/JPS conversation analyzer | Command line | Analyse conversation exports using common-ground and joint-problem-space measures. |
| Interprism citation-aware dialogue | Browser | Explore claims through a cited conversational interface. |
| **Tools for collaboration and coordination** | | |
| Collaborative card canvas | Browser | Arrange shared cards with repository or Fluid-backed synchronization. |
| Collaborative prompting extension | VS Code extension | Support collaborative prompting and session-file interaction in VS Code. |
| SMM belief explorer | Browser | Inspect recorded shared-mental-model beliefs; the underlying belief-update toolkit is not another interface. |
| Shared-memory Living Document | Browser | Inspect and interact with shared document memory. |
| Collective Attention Grid Generator | Browser | Generate and customize collective attention grids. |
| Collaboration Portfolio | Browser | Explore an interactive collaboration portfolio. |
| Repository People Discovery | Desktop | Generate and import/export candidate collaborator directories from repository context. |
| **Tools for reviewing work and decisions** | | |
| Decision ledger capture and review | VS Code panel | Extract decisions from concurrent sessions and review a live structured ledger. |
| Decision Minimap | Browser | Render decision minimaps from session transcripts. |
| Edit-rationale collection and review | Browser | Observe document edits/comments and review attributed rationale representations. |
| ChatIndex Explorer | Browser / command line | Explore and learn from local Copilot CLI session history. |
| Repository commit-history viewer | Browser / desktop | Inspect recorded repository commits through a purpose-built interface. |
| Repository issue workspace | Browser | Browse and interact with GitHub issue records. |
| Per-teammate Living Doc | Browser | View a self-updating spec derived from goals/sources and completion traces. |
| **Tools for agent and prototype development** | | |
| Copilot session workbench | Browser / desktop | Manage and converse with AI sessions in Assembly host surfaces. |
| Harness input authoring | Browser / command line | Author structured inputs for selected AI harnesses through prose, promptions or a chat-like UI. |
| Native Prompt Builder | Desktop | Generate, edit, test and save system/user prompt pairs for Copilot sessions. |
| Prototype Discovery and Lifecycle Workbench | Desktop | Discover repository prototypes, maintain a directory and expose install/start/open/stop controls. |